\documentclass[11pt,a4paper]{article}

\usepackage[T1]{fontenc}
\usepackage[dvipsnames]{xcolor}
\usepackage{amsmath,amssymb,amsthm,mathtools}
\usepackage{enumitem,booktabs,graphicx,authblk,microtype}
\usepackage{float}
\usepackage{array}
\usepackage[normalem]{ulem}
\usepackage[square,semicolon]{natbib}
\usepackage[margin=1in]{geometry}
\usepackage{bm}
\usepackage{tikz}
\usepackage{pgfplots}
\pgfplotsset{compat=1.17}

\usepackage[colorlinks=true,linkcolor=NavyBlue,citecolor=ForestGreen,urlcolor=NavyBlue]{hyperref}
\usepackage[nameinlink,capitalise,noabbrev]{cleveref}
\IfFileExists{libertine.sty}{\usepackage[tt=false]{libertine}}{\usepackage{mathptmx}}
\newtheorem{theorem}{Theorem}[section]
\newtheorem{lemma}[theorem]{Lemma}
\newtheorem{corollary}[theorem]{Corollary}
\newtheorem{proposition}[theorem]{Proposition}
\theoremstyle{remark}

\crefname{lemma}{Lemma}{Lemmata}
\Crefname{lemma}{Lemma}{Lemmata}
\crefname{algorithm}{Algorithm}{Algorithms}

\theoremstyle{definition}
\newtheorem{definition}[theorem]{Definition}

\floatstyle{ruled}
\newfloat{algorithm}{tbp}{loa}
\floatname{algorithm}{Algorithm}
\newlist{algorithmsteps}{enumerate}{1}
\setlist[algorithmsteps]{label=\arabic*:,leftmargin=2em,itemsep=0pt,parsep=0pt,topsep=3pt}

\newcommand{\MMS}{\operatorname{MMS}}
\newcommand{\ECE}{\operatorname{ECE}}
\newcommand{\ADD}{\textup{\textsc{Add}}}
\newcommand{\DROP}{\textup{\textsc{Drop}}}
\newcommand{\MOVE}{\textup{\textsc{Move}}}

\pgfplotsset{curveA/.style={thick,black},curveB/.style={thick,black,dashdotted},curveC/.style={densely dashed,black!70},curveD/.style={densely dotted,black!70}}

\title{\bf The More You Get, the Less It Counts: Improved\\ EF\texorpdfstring{$\bm{k}$}{k}X with EF1 via Penalized Nash Welfare}
\author[1,2]{Georgios Amanatidis}
\author[1,2]{Anna Korfiati}
\author[3]{Spyridon Matiatos}
\author[4]{Alexandros A.~Voudouris}
\affil[1]{Athens University of Economics and Business, Greece}
\affil[2]{Archimedes, Athena Research Center, Greece}
\affil[3]{National and Kapodistrian University of Athens, Greece}
\affil[4]{University of Southern Denmark, Denmark}
\hypersetup{pdftitle={The More You Get, the Less It Counts: Improved EF$k$X with EF1 via Penalized Nash Welfare},pdfauthor={Georgios Amanatidis, Anna Korfiati, Spyridon Matiatos, Alexandros A. Voudouris}}
\date{}

\begin{document}
\maketitle

\begin{abstract}
We study the fair allocation of indivisible goods among agents with additive valuations, focusing on the notion of envy-freeness up to any $k$ goods (EF$k$X). For every $k\ge 2$, we improve the best known approximation guarantee for EF$k$X from $(k+1)/(k+2)$ to $(\sqrt{4k^2+1}-1)/(2k)$, which, for $k=2$, translates into an improvement from $3/4$ to approximately $0.781$. Moreover, our allocations simultaneously satisfy envy-freeness up to one good (EF1). Our approach computes a partial allocation that is a local optimum of a \textit{penalized Nash welfare} objective and then completes it via envy-cycle elimination. The resulting algorithm runs in pseudo-polynomial time for integer valuations. We also develop a threshold-based variant that, for any $\delta\in(0,1)$, retains a $(1-\delta)$ fraction of both the EF1 and the EF$k$X guarantee and runs in time polynomial in the input size and $1/\delta$. In particular, in polynomial time (even when $k$ is part of the input), this variant achieves better EF1 and EF$k$X guarantees than the algorithm that attains the previously best known EF$k$X guarantee. Finally, we design a polynomial-time drafting algorithm that guarantees exact EF1 together with an EF$k$X guarantee better than that of Round Robin followed by envy-cycle elimination, which was the best previously known EF$k$X guarantee achievable together with EF1.%; for $k=2$, the improvement is from $2/3$ to $1/\sqrt{2}\approx 0.707$.
\end{abstract}

%%%%%%%%%%%%%%%%%%%%%%%%%%%%%%%%%%%%%%%%%%%%%%%%%%%%%%%%%%%%%%%%%%
%%%%%%%%%%%%%%%%%%%%%%%%%%%%%%%%%%%%%%%%%%%%%%%%%%%%%%%%%%%%%%%%%%
\section{Introduction}\label{sec:intro}
%%%%%%%%%%%%%%%%%%%%%%%%%%%%%%%%%%%%%%%%%%%%%%%%%%%%%%%%%%%%%%%%%%
%%%%%%%%%%%%%%%%%%%%%%%%%%%%%%%%%%%%%%%%%%%%%%%%%%%%%%%%%%%%%%%%%%
We study the fair allocation of indivisible goods among agents with non-negative additive valuations. A central notion of fairness in this setting is \emph{envy-freeness}, which requires that every agent values her own bundle at least as much as the bundle of any other agent. However, envy-free allocations need not exist even in instances with just two agents and a single good, which has motivated the study of several relaxations of envy-freeness.

Two of the most prominent relaxations of envy-freeness are envy-freeness up to one good (EF1) and envy-freeness up to any good (EFX). Both allow for envy between agents, provided that it can be eliminated by removing either some good (EF1) \citep{Budish11,LiptonMMS04} or any good (EFX) \citep{CaragiannisKMPSW19} from the envied bundle. A natural generalization of EFX is envy-freeness up to any $k$ goods (EF$k$X) \citep{AkramiRS22}, which requires that envy disappear after the removal of any $k$ goods (or all goods if the bundle contains fewer than $k$), thus giving rise to progressively weaker fairness notions as $k$ increases. Since the existence of EF$k$X allocations for any number of agents is open for every $k\ge 1$, we consider approximate versions of these notions: for $\rho\in(0,1]$, an allocation is $\rho$-EF$k$X if the value of every agent for her own bundle is at least a $\rho$ fraction of her value for what remains of any other bundle after such removals; $\rho$-EF1 and $\rho$-EFX are defined analogously.

While increasing $k$ makes EF$k$X easier to achieve, the notion becomes less effective in controlling envy towards small bundles. In particular, EF$k$X imposes no restrictions on bundles of at most $k$ goods and, for $k\ge 2$, does not even imply any constant approximation guarantee for EF1. To see this, consider two agents with identical valuations for three goods of values $1,H,H$, where $H>1$. Allocating the good of value $1$ to one agent and the other two goods to the other agent satisfies EF$k$X for every $k\ge 2$, but is only $1/H$-EF1, where $1/H$ can be arbitrarily small. It is therefore natural to seek allocations that simultaneously satisfy (approximate) EF$k$X and EF1, with the latter ensuring that any envy, even towards small bundles, can be eliminated by the removal of a single good.

The best known approximation guarantees for EF$k$X are due to \citet{FilosRatsikasKW26}, who proposed two algorithms. The first combines Round Robin with envy-cycle elimination (ECE) and achieves $k/(k+1)$-EF$k$X as well as exact EF1, since the partial allocation computed by Round Robin is EF1 and ECE preserves EF1. For $k\ge 2$, their second algorithm, ApproximateEF$k$X, builds on G3PA, a generalization of the 3PA algorithm of \citet{AmanatidisFS24}, and improves the EF$k$X guarantee to $(k+1)/(k+2)$, but at the expense of EF1: we show in \Cref{app:frkw} that this algorithm cannot guarantee an approximation factor better than $(k+1)/(k(k+2))$ for EF1.

\subsection{Our Results}
For every $k\ge2$ and any number of agents with additive valuations, we improve the approximation guarantee for EF$k$X from $(k+1)/(k+2)$ to $1/\gamma_k$, where
\[
\gamma_k=\frac{1+\sqrt{4k^2+1}}{2k}\,.
\]
In particular, for $k=2$, this translates into an improvement from $3/4$ to approximately $0.781$. Besides achieving this stronger EF$k$X guarantee, the allocations we compute simultaneously satisfy EF1 and $(\gamma_k-1)$-EFX (\Cref{thm:existence}). Interestingly, our result also applies to $k=1$, recovering the simultaneous EF1 and $(\phi-1)$-EFX guarantees of the Draft-and-Eliminate algorithm of \citet{AmanatidisMN20}, where $\phi=(1+\sqrt{5})/2$ is the golden ratio.

Our main conceptual contribution is a simple objective, which we call \emph{penalized Nash welfare}. For a parameter $\gamma>1$, it is the Nash welfare of a partial allocation in which the value of each agent is divided by $\gamma$ for every good she receives beyond the first one. We compute a partial allocation that is a local optimum of this objective with respect to three natural operations, namely \textit{adding} a good from the pool to a bundle, \textit{dropping} a good from a bundle back to the pool, and \textit{moving} a good from one bundle to another, and then allocate the remaining goods via ECE. Each of the three operations enforces one of the properties that our analysis requires. Since moving a good between two bundles leaves the total penalty unchanged, local optimality with respect to moving goods yields EF1, by the standard argument for Nash welfare. Local optimality with respect to dropping goods implies that every good accounts for at least a $(\gamma-1)/\gamma$ fraction of its owner's value for her bundle. This allows us to control envy towards \emph{untouched} bundles, which receive no goods during ECE. Finally, local optimality with respect to adding goods implies that no agent values any unallocated good at more than a $\gamma-1$ fraction of her own bundle. Thus, envy towards \emph{touched} bundles, which do receive goods during ECE, can be eliminated up to a factor of $\gamma$.

A larger penalty improves the guarantee for untouched bundles but weakens that for touched bundles; balancing the two leads to $\gamma_k$, and the analysis is tight for every $\gamma$ (\Cref{prop:sharpness}). Different choices of $\gamma$ give a range of trade-offs between EF$k$X and EFX, all with EF1; the same local optima also yield approximate PMMS and GMMS guarantees (\Cref{thm:shares}). We therefore believe that penalized Nash welfare is a useful tool beyond EF$k$X, whenever a partial allocation with a controlled pool is to be completed via ECE.

While our algorithm for computing an exact local optimum of the penalized Nash welfare objective runs in pseudo-polynomial time for integer valuations (\Cref{prop:pseudo}), we show that by sacrificing a small fraction of the fairness guarantees, we can achieve polynomial running time. In particular, for any $\delta\in(0,1)$, a threshold-based variant of our algorithm retains a $(1-\delta)$ fraction of each fairness guarantee in time polynomial in the input size and $1/\delta$ (\Cref{thm:polynomial}). For an appropriate choice of $\delta$, this variant achieves better EF1 and EF$k$X guarantees than the ApproximateEF$k$X algorithm of \citet{FilosRatsikasKW26} (\Cref{cor:benchmark}). Moreover, it runs in polynomial time even when $k$ is part of the input, whereas the running-time analysis of ApproximateEF$k$X guarantees polynomial time only when $k$ is a constant. However, the loss of exact EF1 is not merely an artifact of our analysis; we show that the threshold-based algorithm may indeed produce allocations that violate EF1 (see the end of \Cref{sec:polynomial}).

To obtain improved EF$k$X guarantees in polynomial time without sacrificing EF1, we introduce a second algorithm, which we refer to as layered drafting. For every $k\ge2$, the algorithm computes allocations that simultaneously satisfy EF1 and $(k+\sqrt{k^2+4}-2)/(2k)$-EF$k$X (\Cref{cor:layered}). This improves upon the guarantee of $k/(k+1)$ that \citet{FilosRatsikasKW26} established for Round Robin followed by ECE, which was the best EF$k$X guarantee known to be achievable together with EF1. In particular, for $k=2$, the approximation factor improves from $2/3$ to $1/\sqrt{2}\approx0.707$. \Cref{tab:main} compares the fairness guarantees and running times of our algorithms with those of previous work.

\begin{table}[htbp]
\centering
\small
\renewcommand{\arraystretch}{1.35}
\begin{tabular}{@{}>{\raggedright\arraybackslash}p{0.31\linewidth} c c >{\raggedright\arraybackslash}p{0.29\linewidth}@{}}
\toprule
Algorithm & EF1 factor & EF$k$X factor & Running time\\
\midrule
Exact penalized Nash welfare search (\Cref{alg:exact})
  & $1$ & $\frac{\sqrt{4k^2+1}-1}{2k}$ & Pseudo-polynomial for integer valuations\\
Threshold penalized Nash welfare search (\Cref{alg:polynomial})
  & $1-\delta$ & $(1-\delta)\frac{\sqrt{4k^2+1}-1}{2k}$ & Polynomial in the input size and $1/\delta$\\
Layered drafting (\Cref{alg:layered})
  & $1$ & $\frac{k+\sqrt{k^2+4}-2}{2k}$ & Polynomial\\
\midrule
ApproximateEF$k$X  \citep{FilosRatsikasKW26}
  & $\le\frac{k+1}{k(k+2)}$ & $\frac{k+1}{k+2}$ & Polynomial for constant $k$\\
Round Robin followed by ECE \citep{FilosRatsikasKW26}
  & $1$ & $\frac{k}{k+1}$ & Polynomial\\
\bottomrule
\end{tabular}
\caption{Comparison of the simultaneous EF1 and EF$k$X guarantees and running times of our algorithms with those of previous work for $k\ge2$. The upper bound on the EF1 approximation achieved by ApproximateEF$k$X is shown in \Cref{app:frkw}.}
\label{tab:main}
\end{table}

Beyond the envy-based fairness notions discussed above, we also consider pairwise and groupwise maximin share fairness, which assess the value an agent receives relative to what she could guarantee herself by repartitioning the goods allocated to a pair or a group of agents that includes her. For $k=2$, we show that the allocations computed by both penalized Nash welfare algorithms are $(\phi-1)$-PMMS and $1/(3\gamma_2)$-GMMS, where $1/(3\gamma_2)\approx0.26$, up to a factor of $1-\delta$ for the threshold variant (\Cref{thm:shares}). We also show that the allocations computed by layered drafting are $2/(k+\sqrt{k^2+4})$-EFX and $2/(k+\sqrt{k^2+4})$-GMMS (\Cref{cor:layered-shares}). Finally, we show that computing a partial allocation that globally maximizes the penalized Nash welfare is strongly NP-hard for every fixed penalty in $(1,3/2)$, which includes $\gamma_k$ for every $k\ge 2$, even for polynomially bounded integer valuations (\Cref{thm:hardness}).

\subsection{Related Work}\label{sec:related}
We refer to the survey of \citet{AABFLMVW23} for an overview of fair division of indivisible goods and discuss below the work most relevant to ours.

The envy-cycle elimination algorithm of \citet{LiptonMMS04} was among the first approaches to computing EF1 allocations. A connection between fairness and efficiency was later established by \citet{CaragiannisKMPSW19}, who showed that allocations maximizing Nash welfare are both EF1 and Pareto optimal. \citet{BarmanKV18} provided a pseudo-polynomial-time algorithm for achieving these two guarantees simultaneously. For a constant number of agents, polynomial-time algorithms were developed by \citet{GargM24} and, for the stronger efficiency notion of fractional Pareto optimality, by \citet{Mahara26}.

Although EFX allocations need not exist even for submodular valuations \citep{AkramiMMMSSW26}, their existence for an arbitrary number of agents with additive valuations remains an open question. \citet{PlautR20} showed that $1/2$-EFX allocations always exist for subadditive valuations, while \citet{AmanatidisMN20} improved the approximation factor for additive valuations to $\phi-1$. Exact EFX allocations are known to exist for three agents \citep{ChaudhuryGM24} and for any number of agents with at most two \citep{Mahara23} or three \citep{PrakashGNV25} distinct additive valuation functions. Improved approximation guarantees for EFX have also been established under restrictions on the ordinal preferences of the agents \citep{MarkakisS23} and for small numbers of agents: $2/3$-EFX allocations are guaranteed to exist for up to seven agents \citep{AmanatidisFS24} and, more recently, for up to eight agents \citep{FilosRatsikasKW26}. Other relaxations of EFX include envy-freeness up to one less-preferred good (EFL) \citep{BarmanBKN18}, envy-freeness up to a random good (EFR), introduced by \citet{FarhadiHLSY21}, who established an approximation factor of $\sqrt{3}-1$ in polynomial time, and epistemic EFX (EEFX), introduced by \citet{CaragiannisGRSV23}, who established its existence and polynomial-time computability for additive valuations.

Another prominent notion of fairness for the allocation of indivisible goods is maximin share fairness (MMS), introduced by \citet{Budish11}. Since MMS allocations need not exist even for additive valuations \citep{KurokawaPW18}, substantial attention has been devoted to their approximation. The initial approximation factor of $2/3$ \citep{KurokawaPW18,AmanatidisMNS17} was improved to $3/4$ by \citet{GhodsiHSSY21}, with a polynomial-time algorithm achieving this factor subsequently developed by \citet{GargT21}. \citet{AkramiG24} broke the $3/4$ barrier by establishing a factor of $3/4+3/3836$, while more recent works improved the factor to $10/13$ \citep{HeidariKSS26} and $7/9$ \citep{HuangZ26}. On the negative side, the impossibility bound of $39/40$ established by \citet{FeigeST22} was recently improved to $20/21$ by \citet{EzraG26}. Two related notions are pairwise maximin share fairness (PMMS) \citep{CaragiannisKMPSW19} and groupwise maximin share fairness (GMMS) \citep{BarmanBKN18}, the latter of which implies both MMS and PMMS. For PMMS, \citet{Kurokawa17} established an approximation factor of approximately $0.781$, while recent works have shown that PMMS allocations need not exist even for additive valuations \citep{Aziz26,Golz26,BeiLLLT26}. For GMMS, the approximation factor of $1/2$ established by \citet{BarmanBKN18} was improved to $4/7$ by \citet{AmanatidisMN20} and \citet{ChaudhuryKMS21}, and subsequently to $\phi-1$ by \citet{AmanatidisKMS27}.

The relationships between approximations of different fairness notions were studied by \citet{AmanatidisBM18}. Since different notions capture different aspects of fairness, several works have focused on achieving multiple guarantees simultaneously. Closer to our work, the Draft-and-Eliminate algorithm of \citet{AmanatidisMN20} achieves EF1 together with $(\phi-1)$-EFX and $2/3$-PMMS. \citet{AmanatidisKMS27} introduced Match-Draft-and-Eliminate, a variant of Draft-and-Eliminate that retains the EF1 and $(\phi-1)$-EFX guarantees while also achieving $(\phi-1)$-GMMS. \citet{AkramiR25} established the existence of complete allocations that are simultaneously EF1 and $2/3$-MMS, as well as partial allocations that are simultaneously EFX and $2/3$-MMS. Similarly to our approach, they obtain polynomial running time by slightly relaxing both fairness guarantees. Recent works have also explored the compatibility of envy-based notions with alternative share-based notions. \citet{Feige25} introduced the residual maximin share (RMMS) and established its compatibility with EFL, while \citet{AkramiFMMR26} used RMMS to establish the existence of allocations that simultaneously satisfy EFL and EEFX. \citet{AkramiAM26} showed that, for any $\varepsilon\in(0,1)$, an allocation that is EFL, $(1-\varepsilon)$-approximate with respect to the minimum EFX share (MXS) of \citet{CaragiannisGRSV23}, and $2n/(3n-1)$-approximate with respect to the AnyPrice share (APS) of \citet{BabaioffEF24} can be computed in time polynomial in the input size and $1/\varepsilon$.

The notion of EF$k$X was introduced by \citet{AkramiRS22}, who established the existence of EF2X allocations for restricted additive valuations, in which every agent values each good $g$ at either $0$ or a common value $v_g$. Subsequently, \citet{AshuriGS25} showed that EF2X allocations exist for four agents with cancelable valuations and can be computed in polynomial time for three agents. The approximation of EF$k$X for any number of agents with additive valuations was initiated by \citet{FilosRatsikasKW26}, whose results we discussed above.

Several works have explored the use of partial allocations as a means of achieving EFX. \citet{CaragiannisGH19} showed that partial EFX allocations can achieve at least half of the maximum Nash welfare, while \citet{ChaudhuryKMS21} established the existence of partial EFX allocations with at most $n-1$ unallocated goods, such that no agent envies the set of unallocated goods. The trade-offs between approximate EFX and Nash welfare were further studied by \citet{FeldmanMP24}. In our approach, as in \citet{MarkakisS23}, \citet{AmanatidisFS24}, and \citet{FilosRatsikasKW26}, partial allocations serve a different purpose: by controlling the value of each unallocated good relative to that of the current bundles, we can complete the allocation via ECE with limited loss in the EF$k$X and EFX guarantees. The novelty of our approach lies in obtaining this control through local optimality with respect to the penalized Nash welfare.

%%%%%%%%%%%%%%%%%%%%%%%%%%%%%%%%%%%%%%%%%%%%%%%%%%%%%%%%%%%%%%%%%%
%%%%%%%%%%%%%%%%%%%%%%%%%%%%%%%%%%%%%%%%%%%%%%%%%%%%%%%%%%%%%%%%%%
\section{Preliminaries}\label{sec:prelim}
%%%%%%%%%%%%%%%%%%%%%%%%%%%%%%%%%%%%%%%%%%%%%%%%%%%%%%%%%%%%%%%%%%
%%%%%%%%%%%%%%%%%%%%%%%%%%%%%%%%%%%%%%%%%%%%%%%%%%%%%%%%%%%%%%%%%%
Let $N$ be a set of $n$ agents and $M$ a set of $m$ indivisible goods. Each agent $i\in N$ has a non-negative \emph{valuation function} $v_i:M\to\mathbb{R}_{\ge 0}$ specifying her value for each good. We assume that the valuations are \emph{additive}, meaning that the value of agent $i$ for any bundle of goods $T\subseteq M$ is $v_i(T)=\sum_{g\in T}v_i(g)$. For our algorithmic results, we further assume that the values of the goods are rational numbers encoded in binary. A \emph{partial allocation} $\mathcal X=(X_i)_{i\in N}$ assigns to each agent $i\in N$ a bundle $X_i\subseteq M$, with the bundles being pairwise disjoint. The set $P=M\setminus\bigcup_{i\in N}X_i$ of unallocated goods is referred to as the \emph{pool}. 
%An allocation is \emph{complete} if all goods are allocated, that is, if $P=\varnothing$.
A partial allocation in which all goods are allocated, that is, with $P=\varnothing$, is called a \emph{complete allocation}, or simply an \emph{allocation}.
We refer to a partial allocation in which every agent receives exactly one good as a \emph{singleton allocation}.

\begin{definition}[Fairness notions]\label{def:fairness}
Let $\rho\in(0,1]$ and let $k\ge 1$ be an integer. A partial or complete allocation $\mathcal X=(X_i)_{i\in N}$ is:
\begin{itemize}%[leftmargin=25pt]
\item \textbf{$\rho$-EF1} if, for every pair of agents $i,j\in N$ with $X_j\ne\varnothing$, there exists a good $g\in X_j$ such that
$v_i(X_i)\ge \rho\,v_i(X_j\setminus\{g\})$.
\item \textbf{$\rho$-EF$k$X} if, for every pair of agents $i,j\in N$ and every subset $D\subseteq X_j$ with $|D|=\min\{k,|X_j|\}$,
$v_i(X_i)\ge \rho\,v_i(X_j\setminus D)$.
\end{itemize}
For $k=1$, we refer to $\rho$-EF$k$X as $\rho$-EFX, and for $\rho=1$, we omit $\rho$ and simply write EF1, EF$k$X, and EFX.
\end{definition}
\noindent
Note that the goods in $D$ (i.e., the goods considered for removal) may have zero value to agent $i$; that is, we use the stronger of the two variants of EF$k$X, which, for $k=1$, is sometimes denoted by EFX$_0$. Hence, our positive results also hold for the weaker variant, in which only goods of positive value to agent $i$ are removed. % Our lower-bound examples hold for both variants.

\subsection{Envy-Cycle Elimination}
We will use the \emph{envy-cycle elimination} (ECE) algorithm of \citet{LiptonMMS04} to complete partial allocations; see \cref{alg:ece}. Given a partial allocation $\mathcal X$, the corresponding \emph{envy graph} is a directed graph with vertex set $N$ and an edge from agent $i$ to agent $j$ if $v_i(X_j)>v_i(X_i)$. A source in this graph represents an agent whose bundle is not envied by any other agent. The algorithm iteratively allocates an arbitrary good from the pool to a source of the envy graph. If the graph contains directed cycles, either initially or after the allocation of a good, the algorithm eliminates them through cyclic exchanges of bundles, thus ensuring the existence of a source before allocating the next good. This process continues until all goods have been allocated.

It is well known that ECE runs in polynomial time \citep{LiptonMMS04}. An important property of the algorithm is that the value of each agent for her own bundle never decreases: eliminating an envy cycle strictly increases the value of every participating agent for her own bundle, while allocating an additional good can only weakly increase the value of the recipient for her bundle. Furthermore, any envy arising from the allocation of a good to a source can be eliminated by removing that same good.

\begin{algorithm}[H]
\caption{Envy-cycle elimination $\ECE(\mathcal X,P)$}\label{alg:ece}
\noindent\textbf{Input.} A partial allocation $\mathcal X$ and its pool $P$.\par
\noindent\textbf{Output.} A complete allocation.\par
\begin{algorithmsteps}
\item \textbf{while} $P\ne\varnothing$ \textbf{do}
  \item \hspace*{1em}\textbf{while} the envy graph contains a directed cycle \textbf{do}
    \item \hspace*{2em}Rotate bundles along any directed cycle and rebuild the graph.
  \item \hspace*{1em}\textbf{end while}
  \item \hspace*{1em}Choose a source $s$ and a good $g\in P$.
  \item \hspace*{1em}$X_s\gets X_s\cup\{g\}$. 
  \item \hspace*{1em}$P\gets P\setminus\{g\}$.
\item \textbf{end while}
\item \textbf{return} $\mathcal X$.
\end{algorithmsteps}
\end{algorithm}

To understand how completing a partial allocation using ECE affects its fairness guarantees, we compare the value of each agent for her own bundle in the resulting allocation $\mathcal A=(A_i)_{i\in N}$ with her value for the other bundles. Our analysis distinguishes between two types of bundles: \emph{touched} bundles, which have received at least one good from the pool during ECE, and \emph{untouched} bundles, which have not. Since the elimination of envy cycles only changes the owners of the bundles and not their contents, every untouched bundle is identical to some bundle of the initial partial allocation. For touched bundles, we can instead exploit the fact that no agent envies the bundle just before the last good is added to it.

The following lemma builds on an argument used to establish EFX guarantees \citep{MarkakisS23,AmanatidisFS24} and EF$k$X guarantees \citep{FilosRatsikasKW26} when completing partial allocations. We formulate the lemma in a more general way so that it can also be used to establish EF1 and maximin share guarantees.

\begin{lemma}\label{lem:last-insertion}
Let $\beta\ge 0$, and let $\mathcal X$ be a partial allocation with pool $P$ such that $v_i(g)\le \beta\cdot v_i(X_i)$ for every agent $i\in N$ and every good $g\in P$. Let $\mathcal A$ be the complete allocation returned by any execution of $\ECE(\mathcal X,P)$. Then every touched bundle $A_j$ contains a good $g$ such that, for every agent $i\in N$, we have \emph{\,(i)\,} $v_i(A_j\setminus\{g\})\le v_i(A_i)$, \emph{\,(ii)\,} $v_i(g)\le \beta\cdot v_i(A_i)$, and \emph{\,(iii)\,} $v_i(A_j)\le (1+\beta)\cdot v_i(A_i)$.
\end{lemma}

\begin{proof}
Consider a touched bundle $A_j$ and let $g$ be the last good added to it from the pool. Immediately before the allocation of $g$, the bundle consisted of the goods in $A_j\setminus\{g\}$ and was held by an agent who was a source of the envy graph at that time, not necessarily its final owner $j$. Hence, at that point, every agent valued $A_j\setminus\{g\}$ at most as much as her own bundle (including the agent holding $A_j\setminus\{g\}$, trivially). Since the value of each agent for her own bundle never decreases during ECE, we obtain $v_i(A_j\setminus\{g\})\le v_i(A_i)$ for every $i\in N$. Furthermore, since $g$ was originally in the pool, by assumption we have $v_i(g)\le \beta\cdot v_i(X_i)\le \beta\cdot v_i(A_i)$. Combining the two inequalities yields $v_i(A_j)\le (1+\beta)\cdot v_i(A_i)$.
\end{proof}

The following well-known property \citep{LiptonMMS04,AmanatidisMN20} is used repeatedly in our analysis. We give a short proof for completeness.

\begin{lemma}\label{lem:ece-ef1}
Let $\mathcal X$ be an EF1 partial allocation with pool $P$. Then every complete allocation returned by $\ECE(\mathcal X,P)$ is EF1.
\end{lemma}

\begin{proof}
Let $\mathcal A$ be such a complete allocation, and consider two agents $i,j\in N$ with $A_j\ne\varnothing$. If $A_j$ is touched, let $g$ be the last good added to it; exactly as in the proof of \Cref{lem:last-insertion}, we have that $v_i(A_j\setminus\{g\})\le v_i(A_i)$. If $A_j$ is untouched, then $A_j=X_\ell$ for some agent $\ell\in N$. If $\ell=i$, then $v_i(A_j)=v_i(X_i)\le v_i(A_i)$. Otherwise, since $\mathcal X$ is EF1 and $X_\ell\ne\varnothing$, there exists a good $g\in X_\ell$ such that $v_i(X_\ell\setminus\{g\})\le v_i(X_i)\le v_i(A_i)$.
\end{proof}

%%%%%%%%%%%%%%%%%%%%%%%%%%%%%%%%%%%%%%%%%%%%%%%%%%%%%%%%%%%%%%%%%%
%%%%%%%%%%%%%%%%%%%%%%%%%%%%%%%%%%%%%%%%%%%%%%%%%%%%%%%%%%%%%%%%%%
\section{Fair Allocations via Penalized Nash Welfare}\label{sec:exact}
%%%%%%%%%%%%%%%%%%%%%%%%%%%%%%%%%%%%%%%%%%%%%%%%%%%%%%%%%%%%%%%%%%
%%%%%%%%%%%%%%%%%%%%%%%%%%%%%%%%%%%%%%%%%%%%%%%%%%%%%%%%%%%%%%%%%%

In this section, we show how to achieve improved approximation guarantees for EF$k$X while simultaneously satisfying EF1 by exploiting a variant of Nash welfare that penalizes every good an agent receives beyond the first one. Our approach consists of two stages: we first compute a locally optimal partial allocation with respect to the penalized Nash welfare objective and then complete it using ECE. By analyzing touched and untouched bundles separately, we establish the fairness guarantees of the resulting allocation and determine the choice of penalty that maximizes the EF$k$X approximation factor. We also bound the running time of the resulting algorithm for integer valuations; in \Cref{sec:polynomial}, we show how to obtain nearly the same fairness guarantees in polynomial time.

\subsection{Penalized Nash Welfare and Local Optimality}\label{sec:potential}

Given a penalty parameter $\gamma>1$, we define the \emph{penalized Nash welfare} of a partial allocation $\mathcal X$ as
\[
\Phi_\gamma(\mathcal X)
=\prod_{i\in N}\frac{v_i(X_i)}{\gamma^{|X_i|-1}}\,.
\]
Unlike the standard Nash welfare objective, $\Phi_\gamma$ penalizes each good allocated to an agent except the first one by a multiplicative factor of $\gamma$ in the denominator. The purpose of this penalty is to favor returning a good to the pool when its contribution to the value of its owner's bundle is small.

To see why introducing such a penalty is useful, we first show that maximizing Nash welfare alone cannot guarantee any constant approximation of EF$k$X. Consider an instance with two agents $i,j$ and $k+2$ goods $a,x,y_1,\ldots,y_k$. Agent $i$ has value $1$ for good $a$ and value $H>1$ for good $x$, while agent $j$ has value $1$ for good $x$ and value $\xi>0$ for each good $y_\ell$, where $Hk\xi<1$. All other values are zero. The allocation maximizing Nash welfare assigns good $a$ to agent $i$ and all remaining goods to agent $j$. However, even after removing goods $y_1,\ldots,y_k$ from the bundle of agent $j$, agent $i$ has value $H$ for the remaining singleton bundle $\{x\}$, while she has value $1$ for her own bundle. Hence, the EF$k$X approximation factor of this allocation is $1/H$, which can be arbitrarily small. 
The same conclusion holds if agent $i$ has a sufficiently small positive value for each good $y_\ell$, so the example does not rely on the removal of goods of zero value to agent $i$.
The penalty is intended to address precisely this issue by discouraging the allocation of goods such as $y_1,\ldots,y_k$, which contribute relatively little to the value of their owner's bundle.

To compute a local optimum of the penalized Nash welfare, we start from a partial allocation and iteratively improve the objective through a sequence of local changes. To avoid getting stuck at an allocation with zero penalized Nash welfare, we would like to initialize the search with a \emph{positive} partial allocation $\mathcal X$, that is, a partial allocation such that $v_i(X_i)>0$ for every agent $i\in N$. Such a partial allocation exists if and only if the bipartite graph with vertex sets $N$ and $M$ and an edge between agent $i$ and good $g$ whenever $v_i(g)>0$ admits a matching that covers all agents. We refer to instances admitting such a matching as \emph{positive-matching instances}. In all other instances, every partial allocation has zero penalized Nash welfare, and thus no local change can strictly improve it. However, as we show in \Cref{app:zeros}, such instances can be reduced in polynomial time to positive-matching instances without compromising any of our fairness guarantees.

For the remainder of the analysis, we therefore focus on positive-matching instances. We initialize the local search with a positive partial allocation by assigning each agent the good she is matched to. Since every subsequent step strictly increases the penalized Nash welfare, the allocation remains positive throughout the search.

\paragraph{Local moves.}
During the local search, we consider three types of operations. An $\ADD(i,g)$ operation assigns a good $g\in P$ from the pool to agent $i$. A $\DROP(j,g)$ operation returns a good $g\in X_j$ to the pool, provided that $|X_j|\ge 2$. Finally, a $\MOVE(j,i,g)$ operation transfers a good $g\in X_j$ from agent $j$ with $|X_j|\ge 2$ to another agent $i$. For any positive partial allocation $\mathcal X$, each of these operations changes the penalized Nash welfare by the following multiplicative factor:
\begin{align}
\ADD(i,g):&\quad \frac{v_i(X_i)+v_i(g)}{\gamma\cdot v_i(X_i)} \label{eq:add}\\
\DROP(j,g):&\quad \gamma\cdot\left(1-\frac{v_j(g)}{v_j(X_j)}\right) \label{eq:drop}\\
\MOVE(j,i,g):&\quad \left(1+\frac{v_i(g)}{v_i(X_i)}\right)\cdot
\left(1-\frac{v_j(g)}{v_j(X_j)}\right).\label{eq:move}
\end{align}
Note that transferring a good between agents does not change the total number of allocated goods, and since agent $i$ receives one more good and agent $j$ one fewer, the penalty factors cancel out. We say that a positive partial allocation is a \emph{local optimum} if none of the above operations strictly increases its penalized Nash welfare, that is, if all corresponding ratios are at most $1$. Our algorithm (see \Cref{alg:exact}) repeatedly performs improving operations until it reaches a local optimum, and then completes the allocation using ECE.

\begin{algorithm}[htbp]
\caption{Exact penalized Nash welfare search}\label{alg:exact}
\noindent\textbf{Input.} A positive-matching instance and a penalty parameter $\gamma>1$.\par
\noindent\textbf{Output.} A complete allocation obtained by applying ECE to a local optimum.\par
\begin{algorithmsteps}
\item Compute a matching that covers all agents in the bipartite graph of positive valuations and initialize $X_i$ with the good matched to agent $i$.
\item $P\gets M\setminus\bigcup_{i\in N}X_i$.
\item \textbf{while} there is a permitted $\ADD$, $\DROP$, or $\MOVE$ operation that strictly increases $\Phi_\gamma(\mathcal X)$ \textbf{do}
  \item \hspace*{1em}Perform any such operation and update $\mathcal X$ and $P$.
\item \textbf{end while}
\item \textbf{return} $\ECE(\mathcal X,P)$.
\end{algorithmsteps}
\end{algorithm}

Since each operation strictly increases the penalized Nash welfare and there are only finitely many partial allocations, the local search is guaranteed to terminate at a local optimum. 
Note that for positive-matching instances local optima are positive by definition.

\begin{lemma}\label{lem:structure}
Let $\mathcal X$ be a local optimum of $\Phi_\gamma$. Then, the following properties hold:
\begin{enumerate}[label=(\alph*),leftmargin=*]
\item For every agent $i\in N$ and every good $g\in P$, we have $v_i(g)\le(\gamma-1)\cdot v_i(X_i)$.
\item For every agent $j\in N$ and every good $g\in X_j$, we have
\[
\frac{v_j(g)}{v_j(X_j)}\ge\frac{\gamma-1}{\gamma}\,.
\]
In particular, $|X_j|\le \gamma/(\gamma-1)$.
\item For every pair of distinct agents $i,j\in N$ with $|X_j|\ge 2$ and every good $g\in X_j$, we have
\[
\frac{v_i(g)}{v_i(X_i)}\le\frac{v_j(g)}{v_j(X_j)-v_j(g)}\,.
\]
\end{enumerate}
\end{lemma}

\begin{proof}
Since $\mathcal X$ is a local optimum of $\Phi_\gamma$, none of the three types of operations can strictly increase the penalized Nash welfare. For (a), consider an agent $i\in N$ and a good $g\in P$. By the local optimality of $\mathcal X$ with respect to the \ADD{} operation~\eqref{eq:add}, we have
\[
\frac{v_i(X_i)+v_i(g)}{\gamma\cdot v_i(X_i)}\le 1
\quad\Longleftrightarrow\quad
v_i(g)\le(\gamma-1)\cdot v_i(X_i)\,.
\]
For (b), consider an agent $j\in N$ with $|X_j|\ge 2$ and a good $g\in X_j$. By the local optimality of $\mathcal X$ with respect to the \DROP{} operation \eqref{eq:drop}, we have
\[
\gamma\cdot\left(1-\frac{v_j(g)}{v_j(X_j)}\right)\le 1
\quad\Longleftrightarrow\quad
\frac{v_j(g)}{v_j(X_j)}\ge\frac{\gamma-1}{\gamma}\,.
\]
The latter inequality also holds when $|X_j|=1$, since in this case $v_j(g)=v_j(X_j)$. By summing over all goods $g\in X_j$ and using the additivity of the valuations, we obtain
\[
1=\sum_{g\in X_j}\frac{v_j(g)}{v_j(X_j)}
\ge |X_j|\cdot\frac{\gamma-1}{\gamma}\,,
\]
which implies that $|X_j|\le\gamma/(\gamma-1)$.

\smallskip
\noindent 
Finally, for (c), consider two distinct agents $i,j\in N$ with $|X_j|\ge 2$ and a good $g\in X_j$. By the local optimality of $\mathcal X$ with respect to the \MOVE{} operation \eqref{eq:move}, we have
\[
\left(1+\frac{v_i(g)}{v_i(X_i)}\right)\cdot
\frac{v_j(X_j)-v_j(g)}{v_j(X_j)}\le 1\,.
\]
Since $|X_j|\ge 2$ and, by (b), agent $j$ has strictly positive value for every good in $X_j$, we have $v_j(X_j)-v_j(g)>0$. Hence, rearranging the above inequality yields
\[
\frac{v_i(g)}{v_i(X_i)}
\le\frac{v_j(X_j)}{v_j(X_j)-v_j(g)}-1
=\frac{v_j(g)}{v_j(X_j)-v_j(g)}\,.
\]
This completes the proof.
\end{proof}

\subsection{Fairness of a Local Optimum}\label{sec:local}
We now use the properties established in \Cref{lem:structure} to analyze the fairness guarantees of a local optimum. In particular, the condition imposed by the \MOVE{} operation suffices to establish EF1. Combining this condition with the lower bound on the contribution of each good to the value of its owner's bundle allows us to also establish an approximation guarantee for EF$k$X. The proof of the next lemma adapts the argument of \citet{CaragiannisKMPSW19} for allocations of maximum Nash welfare.

\begin{lemma}\label{lem:exact-ef1}
Every local optimum $\mathcal X$ of the penalized Nash welfare is EF1. In particular, for every pair of agents $i,j\in N$, if $g_{\max}\in X_j$ is a good of maximum value to agent $i$, then $v_i(X_j\setminus\{g_{\max}\})\le v_i(X_i)$.
\end{lemma}

\begin{proof}
The EF1 condition holds trivially if $i=j$ or if $|X_j|=1$. So, suppose that $i\ne j$ and $|X_j|\ge 2$. 
By \Cref{lem:structure}(c), for every good $g\in X_j$, we have
\[
\frac{v_i(g)}{v_i(X_i)}
\le\frac{v_j(g)}{v_j(X_j)-v_j(g)}\,.
\]
Multiplying both sides by $v_j(X_j)-v_j(g)$, rearranging, and dividing by $v_j(X_j)$, yields
\begin{align*}
\frac{v_i(g)}{v_i(X_i)}\cdot v_j(X_j)
\le v_j(g)\cdot\left(1+\frac{v_i(g)}{v_i(X_i)}\right)
\Longleftrightarrow
\frac{v_i(g)}{v_i(X_i)}
\le\frac{v_j(g)}{v_j(X_j)}\cdot \left(1+\frac{v_i(g)}{v_i(X_i)}\right) .
\end{align*}
By the definition of $g_{\max}$, we have $v_i(g) \leq v_i(g_{\max})$, and thus
\[
\frac{v_i(g)}{v_i(X_i)}
\le\frac{v_j(g)}{v_j(X_j)}\cdot
\left(1+\frac{v_i(g_{\max})}{v_i(X_i)}\right).
\]
Using this inequality, we obtain
\[
\frac{v_i(X_j)}{v_i(X_i)}
= \sum_{g \in X_j}\frac{v_i(g)}{v_i(X_i)}
\le\left(1+\frac{v_i(g_{\max})}{v_i(X_i)}\right)
\cdot\sum_{g\in X_j}\frac{v_j(g)}{v_j(X_j)}
=1+\frac{v_i(g_{\max})}{v_i(X_i)}\,.
\]
Hence, $v_i(X_j)-v_i(g_{\max})\le v_i(X_i)$, or equivalently, $v_i(X_j\setminus\{g_{\max}\})\le v_i(X_i)$.
\end{proof}

To establish an EF$k$X guarantee, we need to bound the value of the remaining bundle after the removal of any $k$ goods. By \Cref{lem:structure}(b), the removed goods account for at least a $k(\gamma-1)/\gamma$ fraction of the value of the bundle to its owner. Combining this lower bound with the inequality in \Cref{lem:structure}(c), we obtain the following lemma.

\begin{lemma}\label{lem:contributions}
Let $\mathcal X$ be a local optimum of the penalized Nash welfare and let $k\ge1$ be an integer. For every pair of distinct agents $i,j\in N$ with $|X_j|\ge k+1$ and every subset $D\subseteq X_j$ with $|D|=k$, we have
\begin{equation*}
v_i(X_j\setminus D)\le
\left(\frac{\gamma}{k(\gamma-1)}-1\right)\cdot v_i(X_i)\,.
\end{equation*}
\end{lemma}

\begin{proof}
By \Cref{lem:structure}(b), the total value of the goods in $D$ for agent $j$ is
\[
v_j(D)=\sum_{g\in D}v_j(g)
\ge\frac{k(\gamma-1)}{\gamma}\cdot v_j(X_j) > 0 \,,
\]
and thus
\[
\frac{v_j(X_j)}{v_j(D)} \leq \frac{\gamma}{k(\gamma-1)}\,.
\]
Since $D\subseteq X_j\setminus\{g\}$ for every $g\in X_j\setminus D$, we have $v_j(X_j)-v_j(g)\ge v_j(D)$. Hence, by summing the inequality in \Cref{lem:structure}(c) over all goods $g\in X_j\setminus D$, we obtain
\begin{align*}
\frac{v_i(X_j\setminus D)}{v_i(X_i)}
&\le\sum_{g\in X_j\setminus D}
\frac{v_j(g)}{v_j(X_j)-v_j(g)}
\le\sum_{g\in X_j\setminus D}\frac{v_j(g)}{v_j(D)}\\
&=\frac{v_j(X_j)-v_j(D)}{v_j(D)} 
=\frac{v_j(X_j)}{v_j(D)}-1
\le\frac{\gamma}{k(\gamma-1)}-1\,,
\end{align*}
which yields the desired inequality.
\end{proof}

Recall that the EF$k$X condition holds trivially for bundles of at most $k$ goods. In particular, if $\gamma>(k+1)/k$, or equivalently $k+1>\gamma/(\gamma-1)$, then by \Cref{lem:structure}(b) every bundle contains at most $k$ goods, and thus the partial allocation is EF$k$X.

\subsection{Completion and the Choice of Penalty}\label{sec:main}
By \Cref{lem:exact-ef1,lem:ece-ef1}, the complete allocation obtained by our \Cref{alg:exact} is EF1. To establish its EF$k$X guarantees, we distinguish between touched and untouched bundles. For untouched bundles, the bound established in \Cref{lem:contributions} continues to hold, while for touched bundles we can combine the bound on the values of unallocated goods in \Cref{lem:structure}(a) with \Cref{lem:last-insertion}. Balancing the guarantees for these two types of bundles then allows us to determine the optimal choice of penalty.

\begin{theorem}\label{thm:exact-parameter}
Let $1<\gamma\le\phi$. On every positive-matching instance, the allocation computed by \Cref{alg:exact} is EF1, $(\gamma-1)$-EFX, and, for every $k\ge 2$,
\[
\min\left\{\frac{1}{\gamma},\frac{k(\gamma-1)}{k-(k-1)\gamma}\right\}\text{-EF$k$X}\,.
\]
The second term in the minimum is omitted if $\gamma>(k+1)/k$. Combined with the reduction of \Cref{lem:zero-reduction}, the same guarantees can be achieved on every instance.
\end{theorem}

\begin{proof}
Let $\mathcal X$ be the local optimum computed by the algorithm and $\mathcal A$ the complete allocation obtained by applying ECE to $\mathcal X$. By \Cref{lem:exact-ef1,lem:ece-ef1}, $\mathcal A$ is EF1. To establish the EF$k$X guarantee, consider two distinct agents $i,j\in N$ and suppose that $|A_j|\ge k+1$, as otherwise the EF$k$X condition holds trivially. Let $D\subseteq A_j$ be an arbitrary subset of $k$ goods. We distinguish between two cases depending on whether $A_j$ is touched or untouched.
\begin{itemize}
\item \textbf{$A_j$ is touched.} By \Cref{lem:structure}(a) and \Cref{lem:last-insertion} with $\beta=\gamma-1$, we have
\[
v_i(A_j\setminus D)\le v_i(A_j)\le\gamma\cdot v_i(A_i)\,.
\]

\item \textbf{$A_j$ is untouched.} In this case, $A_j=X_\ell$ for some agent $\ell\in N$. If $\ell=i$, then $v_i(A_j\setminus D)\le v_i(X_i)\le v_i(A_i)$. Otherwise, by \Cref{lem:contributions} and the fact that $v_i(A_i)\ge v_i(X_i)$, we have
\[
v_i(A_j\setminus D)
\le\left(\frac{\gamma}{k(\gamma-1)}-1\right)\cdot v_i(X_i)
\le\left(\frac{\gamma}{k(\gamma-1)}-1\right)\cdot v_i(A_i)\,.
\]
Recall that $|A_j|=|X_\ell|\ge k+1$, which, by \Cref{lem:structure}(b), is possible only if $\gamma\le(k+1)/k$.
\end{itemize}
Combining the bounds for touched and untouched bundles, we obtain an EF$k$X approximation factor of
\[
\min\left\{\frac{1}{\gamma},\frac{k(\gamma-1)}{k-(k-1)\gamma}\right\},
\]
where the second term is omitted if $\gamma>(k+1)/k$. In particular, for $k=1$, the two terms are $1/\gamma$ and $\gamma-1$. Since $\gamma\le\phi$, we have $\gamma-1\le 1/\gamma$, and thus the allocation is $(\gamma-1)$-EFX.
\end{proof}

The choice of $\gamma$ determines the trade-off between the guarantees for touched and untouched bundles. As $\gamma$ increases, the approximation factor $1/\gamma$ for touched bundles decreases, while the factor $k(\gamma-1)/(k-(k-1)\gamma)$ for untouched bundles increases. The two factors coincide when $k\gamma^2-\gamma-k=0$, whose positive root is
\[
\gamma_k:=\frac{1+\sqrt{4k^2+1}}{2k}\,.
\]
Since $\gamma_k<1+1/k$, the second term is present in the minimum at $\gamma=\gamma_k$, and thus $\gamma_k$ is the choice of penalty that maximizes the EF$k$X guarantee of \Cref{thm:exact-parameter}. In \Cref{app:sharpness}, we present instances showing that each of the two bounds is tight whenever it determines the guarantee.

\begin{corollary}\label{thm:existence}
For every $k\ge 1$, every instance with additive valuations admits an allocation that is simultaneously EF1, $1/\gamma_k$-EF$k$X, and $(\gamma_k-1)$-EFX.
\end{corollary}

Clearly, on positive-matching instances, such an allocation is computed by \Cref{alg:exact} with $\gamma=\gamma_k$. On other instances, it is computed by combining \Cref{alg:exact} with the reduction of \Cref{lem:zero-reduction}.
For $k=1$, we have $\gamma_1=\phi$, and thus \Cref{thm:existence} recovers the EF1 and $(\phi-1)$-EFX guarantees of Draft-and-Eliminate \citep{AmanatidisMN20}. For $k=2$, the EF2X and EFX approximation factors are
\[
\frac{1}{\gamma_2}=\frac{\sqrt{17}-1}{4}\approx 0.7808
\quad\text{and}\quad
\gamma_2-1=\frac{\sqrt{17}-3}{4}\approx 0.2808\,.
\]
More generally, for every $k\ge 2$, we have
\[
\frac{1}{\gamma_k}>1-\frac{1}{2k}\ge\frac{k+1}{k+2}\,,
\]
which shows that our EF$k$X guarantee improves upon the best previously known guarantee of \citet{FilosRatsikasKW26}.

\begin{figure}[htbp]
\centering
\begin{tikzpicture}[baseline=(current axis.north)]
\begin{axis}[width=8.14cm,height=5.28cm,xlabel={$\gamma$},ylabel={guarantee},
  xmin=1.05,xmax=1.65,ymin=0,ymax=1.02,grid=major,grid style={gray!20},
  tick label style={font=\scriptsize},label style={font=\footnotesize},
  legend style={font=\scriptsize,draw=none,fill=none,at={(0.5,-0.3)},anchor=north},legend columns=2,legend cell align=left]
\addplot[domain=1.05:1.6180,samples=200,curveA] {min(1/x, 2*(x-1)/(2-x))};
\addlegendentry{EF2X}
\addplot[domain=1.05:1.6180,samples=100,curveB] {x-1};
\addlegendentry{EFX: $\gamma-1$}
\addplot[domain=1.05:1.6180,samples=50,curveC] {1/x};
\addlegendentry{$\frac1\gamma$}
\addplot[domain=1.05:1.37,samples=100,curveD] {2*(x-1)/(2-x)};
\addlegendentry{$\frac{2(\gamma-1)}{2-\gamma}$}
\draw[gray!60] (axis cs:1.2808,0) -- (axis cs:1.2808,1.02);
\draw[gray!60] (axis cs:1.3333,0) -- (axis cs:1.3333,1.02);
\draw[gray!60] (axis cs:1.618,0) -- (axis cs:1.618,1.02);
\node[font=\tiny,anchor=south,fill=white,inner sep=1pt] at (axis cs:1.245,0.9) {$\gamma_2$};
\node[font=\tiny,anchor=south,fill=white,inner sep=1pt] at (axis cs:1.37,0.9) {$\frac43$};
\node[font=\tiny,anchor=south,fill=white,inner sep=1pt] at (axis cs:1.585,0.9) {$\phi$};
\addplot[only marks,mark=*,mark size=1.2pt] coordinates {(1.2808,0.7808) (1.3333,0.75) (1.618,0.618) (1.2808,0.2808) (1.3333,0.3333)};
\end{axis}
\end{tikzpicture}\hfill
\begin{tikzpicture}[baseline=(current axis.north)]
\begin{axis}[width=7.04cm,height=5.28cm,xlabel={EF2X guarantee},ylabel={EFX guarantee},
  xmin=0.6,xmax=0.8,ymin=0.25,ymax=0.65,grid=major,grid style={gray!20},
  tick label style={font=\scriptsize},label style={font=\footnotesize}]
\addplot[domain=0.618034:0.780776,samples=60,curveA] {1/x-1};
\addplot[only marks,mark=*,mark size=1.2pt] coordinates {(0.780776,0.280776) (0.75,0.333333) (0.618034,0.618034)};
\node[font=\tiny,anchor=south west] at (axis cs:0.7808,0.2808) {$\gamma_2$};
\node[font=\tiny,anchor=south west] at (axis cs:0.75,0.3333) {$\frac43$};
\node[font=\tiny,anchor=west] at (axis cs:0.6200,0.6100) {$\phi$};
\end{axis}
\end{tikzpicture}
\caption{For $k=2$, the EF2X and EFX guarantees as functions of $\gamma$ (left) and the resulting trade-off for $\gamma\in[\gamma_2,\phi]$ (right). The EF2X guarantee is determined by the minimum of the bounds for touched and untouched bundles. Exact EF1 is guaranteed throughout.}
\label{fig:tradeoff}
\end{figure}
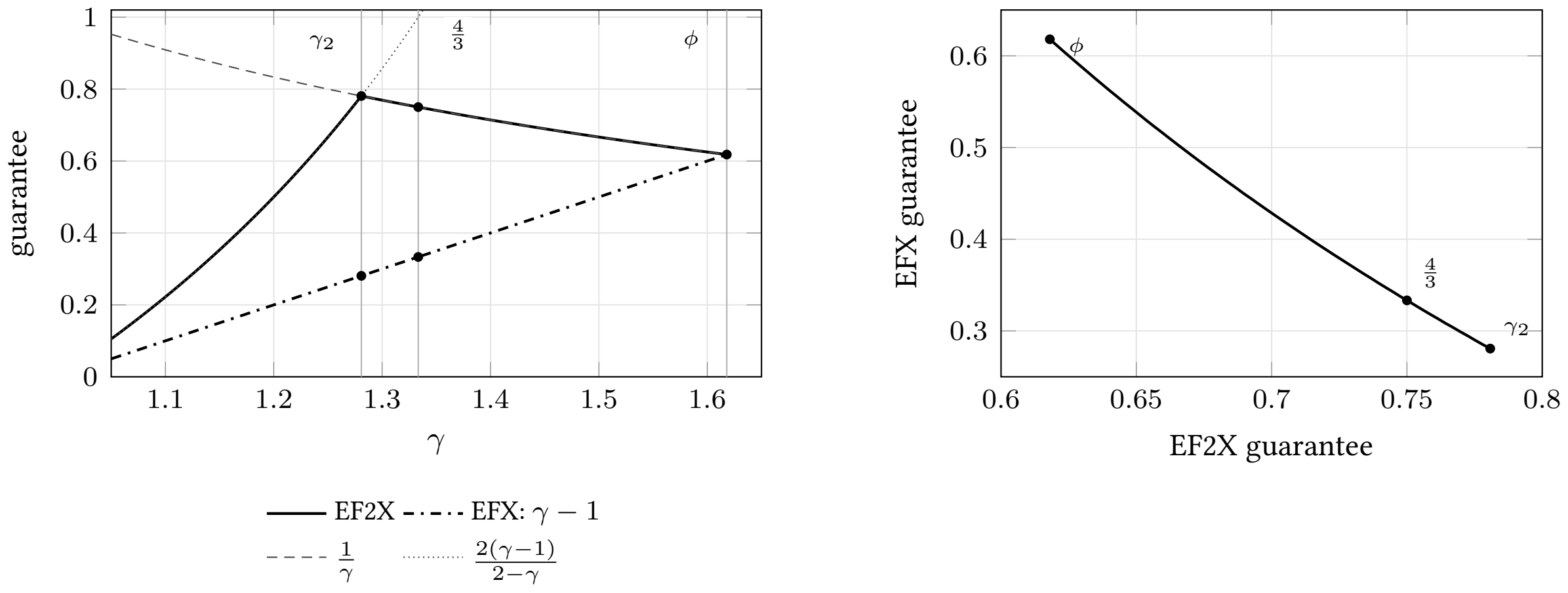

For $k\ge 2$, we chose $\gamma=\gamma_k$ to maximize the EF$k$X guarantee. Increasing $\gamma$ beyond $\gamma_k$ allows us to improve the EFX guarantee at the expense of the EF$k$X guarantee. In particular, by \Cref{thm:exact-parameter}, for every $\gamma\in[\gamma_k,\phi]$, the allocation computed by \Cref{alg:exact} is simultaneously EF1, $1/\gamma$-EF$k$X, and $(\gamma-1)$-EFX. For example, choosing $\gamma=4/3$ yields an allocation that is $3/4$-EF2X, thus matching the guarantee of \citet{FilosRatsikasKW26}, while also being EF1 and $1/3$-EFX; choosing $\gamma=\phi$ recovers the $(\phi-1)$-EFX guarantee. \Cref{fig:tradeoff} illustrates the two approximation factors as functions of $\gamma$ (left) and the resulting trade-off between them (right) for $k=2$.

\subsection{Running Time for Integer Valuations}\label{sec:integer}
Having established the fairness guarantees of our algorithm, we now turn to its running time. In particular, we show that, when all singleton values (i.e., all $v_i(g)$, for $i\in N, g\in M$) are integers, the algorithm reaches a local optimum of the penalized Nash welfare in pseudo-polynomial time. Note that with minor modifications, the same argument also applies to every \textit{rational} penalty $\gamma$.

\begin{proposition}\label{prop:pseudo}
Suppose all singleton values are integers, and let $W=\max_{i\in N}v_i(M)$. 
For every integer $k\ge1$, on positive-matching instances and with $\gamma=\gamma_k$, \Cref{alg:exact} performs at most $13kW^2n\ln W$ improving operations, each of which can be found and executed in polynomial time.
\end{proposition}

\begin{proof}
Let $\gamma=\gamma_k$. To bound the multiplicative increase in the penalized Nash welfare under an improving \ADD{} or \DROP{} operation, we first establish a lower bound on the distance between $\gamma$ and any positive rational number $a/b$. Since $\gamma$ is the positive root of $kx^2-x-k=0$, for any positive integers $a$ and $b$, we have
\[
ka^2-ab-kb^2
=kb^2\left(\frac{a}{b}-\gamma\right)
\left(\frac{a}{b}+\frac{1}{\gamma}\right).
\]
Since $4k^2+1$ lies strictly between $(2k)^2$ and $(2k+1)^2$, $\gamma$ is irrational, and thus the left-hand side of the above equality is a non-zero integer. If $a/b<\gamma+1$, then, since $1<\gamma<2$, we have $a/b+1/\gamma<4$. Consequently,
\[
\left|\frac{a}{b}-\gamma\right|
\ge\frac{1}{kb^2\left(a/b+1/\gamma\right)}
>\frac{1}{4kb^2}\,.
\]
We now consider each of the three types of improving operations.
\begin{itemize}
\item \textbf{\ADD.} By \eqref{eq:add}, the multiplicative increase in the penalized Nash welfare 
is of the form $(a/b)/\gamma$, where $a=v_i(X_i)+v_i(g)$ and $b=v_i(X_i)$ are positive integers with $b\le W$.
Since the operation is improving, $a/b>\gamma$. If $a/b<\gamma+1$, then
\[
\frac{a/b}{\gamma}
=1+\frac{a/b-\gamma}{\gamma}
>1+\frac{1}{4k\gamma W^2}\,.
\]
The same bound holds for the case $a/b\ge\gamma+1$:
\[
\frac{a/b}{\gamma} 
\geq 1 + \frac{1}{\gamma} 
\geq 1+\frac{1}{4k\gamma W^2}\,.
\]

\item \textbf{\DROP.} By \eqref{eq:drop}, the multiplicative increase in the penalized Nash welfare 
is of the form $\gamma/(a/b)$, where $a=v_j(X_j)$ and $b=v_j(X_j)-v_j(g)$ are integers with $b\le a\le W$. Since the operation is improving, we have $b>0$ and $1\le a/b<\gamma$, and thus
\[
\frac{\gamma}{a/b}
=1+\frac{\gamma-a/b}{a/b}
>1+\frac{1}{4k\gamma W^2}\,.
\]

\item \textbf{\MOVE.} By \eqref{eq:move}, the multiplicative increase in the penalized Nash welfare is a rational number with denominator at most $W^2$. Since the operation is improving, this number is strictly larger than $1$, and hence at least $1+1/W^2$.
\end{itemize}
Therefore, every improving operation increases the penalized Nash welfare by a factor of at least $1+1/(4k\gamma W^2)$.
Since every agent is assigned a singleton of positive integer value, the penalized Nash welfare of the initial allocation is at least $1$. In addition, the penalized Nash welfare of any positive partial allocation is at most $W^n$, since $v_i(X_i)\le W$ and $\gamma^{|X_i|-1}\ge1$ for every agent $i$. Consequently, if the algorithm performs $T$ improving operations, then
\[
\left(1+\frac{1}{4k\gamma W^2}\right)^T\le W^n\,.
\]
Taking logarithms and using the inequality $\ln(1+x)\ge x/2$ for $0<x\le 1$ with $x=1/(4k\gamma W^2)$, we obtain
\[
T\le
\frac{n\ln W}{\ln\left(1+\frac{1}{4k\gamma W^2}\right)}
\le 8\gamma kW^2n\ln W
\le 13kW^2n\ln W\,,
\]
where the last inequality follows from $8\gamma\le 8\phi<13$.

Finally, since $\gamma$ is the positive root of $kx^2-x-k=0$, all improving operations can be identified exactly, and since there are $O(nm)$ possible operations, an improving one can be found and executed in polynomial time.
\end{proof}

%%%%%%%%%%%%%%%%%%%%%%%%%%%%%%%%%%%%%%%%%%%%%%%%%%%%%%%%%%%%%%%%
\section{Polynomial-Time Threshold Search}\label{sec:polynomial}
%%%%%%%%%%%%%%%%%%%%%%%%%%%%%%%%%%%%%%%%%%%%%%%%%%%%%%%%%%%%%%%%
To obtain a polynomial-time algorithm for arbitrary rational valuations, we modify the local search procedure to perform only operations that increase the penalized Nash welfare by a factor greater than $1+\varepsilon$, for some fixed $\varepsilon>0$. Although this weakens the structural properties established in \Cref{lem:structure}, we show that, by increasing the penalty from $\gamma_k$ to $(1+\varepsilon)\gamma_k$, we can obtain fairness guarantees arbitrarily close to those of the exact algorithm. With this choice of $\gamma$, the termination condition for \DROP{} operations still yields the same lower bound $(\gamma_k-1)/\gamma_k$ on the contribution of each good to its owner's bundle, while the conditions for \ADD{} and \MOVE{} operations are weakened by factors which we absorb into a $(1-\delta)$ loss in the guarantees.

\begin{algorithm}[htbp]
\caption{Threshold penalized Nash welfare search}\label{alg:polynomial}
\noindent\textbf{Input.} A rational positive-matching instance, $k\ge1$, and rational $\delta\in(0,1)$.\par
\noindent\textbf{Output.} A complete allocation $\mathcal A$.\par
\begin{algorithmsteps}
\item Set $k\gets\min\{k,m\}$, $\varepsilon\gets\delta/(10k)$, and $\gamma\gets(1+\varepsilon)\gamma_k$.
\item Compute a matching that covers all agents in the bipartite graph of positive valuations and initialize $X_i$ with the good matched to agent $i$.
\item $P\gets M\setminus\bigcup_{i\in N}X_i$.
\item \textbf{while} a permitted operation increases $\Phi_\gamma(\mathcal X)$ by a factor greater than $1+\varepsilon$ \textbf{do}
  \item \hspace*{1em}Perform any such $\ADD$, $\DROP$, or $\MOVE$ and update $\mathcal X,P$.
\item \textbf{end while}
\item \textbf{return} $\ECE(\mathcal X,P)$.
\end{algorithmsteps}
\end{algorithm}

By the reduction in \Cref{app:zeros}, it suffices to consider positive-matching instances. As in \Cref{alg:exact}, the partial allocation remains positive throughout the search, since every performed operation increases the penalized Nash welfare. Without loss of generality, we may also assume that $1\le k\le m$. If $k>m$, the EF$k$X condition holds trivially, and running the algorithm with $m$ in place of $k$ yields the same EF1 guarantee and at least as strong an EFX guarantee, since $\gamma_k$ is decreasing in $k$. 

We first establish analogues of the structural properties in \Cref{lem:structure} for the partial allocation obtained at the end of the threshold search and its completion using ECE.

\begin{lemma}\label{lem:scaling}
Let $\mathcal X$ be the partial allocation obtained at the end of the local search in \Cref{alg:polynomial}, and let $\mathcal A$ be the complete allocation obtained by applying ECE to $\mathcal X$. The following properties hold.
\begin{enumerate}[label=(\alph*),leftmargin=*]
\item For every agent $j\in N$ with $|X_j|\ge2$ and every good $g\in X_j$, we have
\[
\frac{v_j(g)}{v_j(X_j)}
\ge\frac{\gamma_k-1}{\gamma_k}\,.
\]

\item For every pair of distinct agents $i,j\in N$ with $|X_j|\ge2$ and every good $g\in X_j$, we have
\[
\frac{(1-\delta)\cdot v_i(g)}{v_i(A_i)}
\le\frac{v_j(g)}{v_j(X_j)-v_j(g)}\,.
\]

\item For every touched bundle $A_j$, there exists a good $g^*\in A_j$ such that, for every agent $i\in N$,
\[
v_i(A_j\setminus\{g^*\})\le v_i(A_i)
\quad\text{and}\quad
(1-\delta)\cdot v_i(A_j)\le\gamma_k\cdot v_i(A_i)\,.
\]
\end{enumerate}
\end{lemma}

\begin{proof}
Recall that $\varepsilon=\delta/(10k)$ and $\gamma=(1+\varepsilon)\gamma_k$. Since the local search has terminated, every permitted operation changes the penalized Nash welfare by a multiplicative factor of at most $1+\varepsilon$.

\medskip
\noindent 
\textbf{(a)} and \textbf{(b)}
Consider two distinct agents $i,j\in N$ with $|X_j|\ge2$ and a good $g\in X_j$. 
By the \DROP{} condition in \eqref{eq:drop}, we have
\[
\gamma\left(1-\frac{v_j(g)}{v_j(X_j)}\right)
\le1+\varepsilon
\Longleftrightarrow
\frac{v_j(g)}{v_j(X_j)}
\ge1-\frac{1+\varepsilon}{\gamma}
=\frac{\gamma_k-1}{\gamma_k}\,.
\]
By the \MOVE{} condition in \eqref{eq:move} and the fact that $v_i(A_i)\ge v_i(X_i)$, we have
\begin{align*}
\left(1+\frac{v_i(g)}{v_i(A_i)}\right)
\left(1-\frac{v_j(g)}{v_j(X_j)}\right)
\le
\left(1+\frac{v_i(g)}{v_i(X_i)}\right)
\left(1-\frac{v_j(g)}{v_j(X_j)}\right)
\le 1+\varepsilon\,.
\end{align*}
Since $|X_j|\ge2$ and, by (a), agent $j$ has positive value for every good in $X_j$, we have $v_j(X_j)-v_j(g)>0$. Hence, rearranging yields
\[
\frac{v_i(g)}{v_i(A_i)}
\le\frac{v_j(g)+\varepsilon\cdot v_j(X_j)}
{v_j(X_j)-v_j(g)}\,.
\]
By the definition of $\gamma_k$, we have $\gamma_k-1\ge1/(2k)$ and $\gamma_k<2$, since $\sqrt{4k^2+1}>2k$ and $\gamma_k\le\gamma_1=\phi$. Hence,
\[
\frac{v_j(g)}{v_j(X_j)}
\ge\frac{\gamma_k-1}{\gamma_k}
>\frac{1}{4k}
>\frac{1}{10k}
=\frac{\varepsilon}{\delta}\,,
\]
which implies that $\varepsilon\cdot v_j(X_j)\le\delta\cdot v_j(g)$.
Combining the above inequalities, we obtain
\begin{align*}
\frac{(1-\delta)\cdot v_i(g)}{v_i(A_i)}
&\le
\frac{(1-\delta)\cdot
\bigl(v_j(g)+\varepsilon\cdot v_j(X_j)\bigr)}
{v_j(X_j)-v_j(g)}\\
&\le
\frac{(1-\delta)(1+\delta)\cdot v_j(g)}
{v_j(X_j)-v_j(g)}\\
&\le
\frac{v_j(g)}{v_j(X_j)-v_j(g)}\,.
\end{align*}

\medskip
\noindent 
\textbf{(c)}
By the \ADD{} condition in \eqref{eq:add}, for every agent $i\in N$ and every good $g\in P$, we have
\[
\frac{v_i(X_i)+v_i(g)} {\gamma\cdot v_i(X_i)} \le1+\varepsilon
\Longleftrightarrow
v_i(g)\le \bigl((1+\varepsilon)^2\gamma_k-1\bigr)\cdot v_i(X_i)\,.
\]
Since $\gamma_k\le\phi$ and $\varepsilon<1/10$, we have $\gamma_k(2+\varepsilon)\le2.1\phi<4$, and thus
\begin{align*}
(1+\varepsilon)^2\gamma_k-1
=\gamma_k-1+\gamma_k(2+\varepsilon)\varepsilon
\le\gamma_k-1+4\varepsilon\,.
\end{align*}
Thus, by \Cref{lem:last-insertion} with $\beta=\gamma_k-1+4\varepsilon$, every touched bundle $A_j$ contains a good $g^*$ such that, for every agent $i\in N$,
\[
v_i(A_j\setminus\{g^*\})\le v_i(A_i)
\quad\text{and}\quad
v_i(g^*)\le(\gamma_k-1+4\varepsilon)\cdot v_i(A_i)\,.
\]
Since $4\varepsilon\le\frac{\delta}{2k}\le\delta(\gamma_k-1)$, where the first inequality holds since $4\varepsilon=\frac{2\delta}{5k}$, 
we obtain
\begin{align*}
(1-\delta)\cdot v_i(g^*)
\le(1-\delta)(1+\delta)(\gamma_k-1)\cdot v_i(A_i)
\le(\gamma_k-1)\cdot v_i(A_i)\,.
\end{align*}
Therefore,
\begin{align*}
(1-\delta)\cdot v_i(A_j)
&=(1-\delta)\cdot v_i(A_j\setminus\{g^*\})
+(1-\delta)\cdot v_i(g^*)\\
&\le v_i(A_i)+(\gamma_k-1)\cdot v_i(A_i)\\
&=\gamma_k\cdot v_i(A_i)\,.
\end{align*}
This completes the proof.
\end{proof}

We are now ready to establish the fairness guarantees and running time of the threshold search algorithm. The proof of the fairness guarantees follows similar arguments to those used in the analysis of the exact algorithm, using the bounds of \Cref{lem:scaling}.

\begin{theorem}\label{thm:polynomial}
For every $k\ge1$ and rational $\delta\in(0,1)$, \Cref{alg:polynomial}, combined with the reduction of \Cref{lem:zero-reduction}, computes a complete allocation that is simultaneously $(1-\delta)$-EF1, $(1-\delta)/\gamma_k$-EF$k$X, and $(1-\delta)(\gamma_k-1)$-EFX in time polynomial in the input size and $1/\delta$.
\end{theorem}

\begin{proof}
Let $\mathcal X$ be the partial allocation at the end of the local search and $\mathcal A$ the complete allocation obtained by applying ECE to $\mathcal X$. Consider two distinct agents $i,j\in N$. We distinguish between two cases depending on whether $A_j$ is touched or untouched.

\begin{itemize}
\item \textbf{$A_j$ is touched.} By \Cref{lem:scaling}(c), there exists a good $g^*\in A_j$ such that
\[
v_i(A_j\setminus\{g^*\})\le v_i(A_i)\,.
\]
Furthermore, for every subset $D\subseteq A_j$,
\[
(1-\delta)\cdot v_i(A_j\setminus D)
\le(1-\delta)\cdot v_i(A_j)
\le\gamma_k\cdot v_i(A_i)\,.
\]

\item \textbf{$A_j$ is untouched.} In this case, $A_j=X_\ell$ for some agent $\ell\in N$. If $\ell=i$, then $v_i(A_j)=v_i(X_i)\le v_i(A_i)$. Furthermore, if $|X_\ell|=1$, then the EF1, EFX, and EF$k$X conditions hold trivially. We may thus assume that $\ell\ne i$ and $|X_\ell|\ge2$. Let $g_{\max}$ be a good in $X_\ell$ of maximum value to agent $i$. 
By \Cref{lem:scaling}(b), for every good $g\in X_\ell$, we have
\begin{align*}
&\frac{(1-\delta)\cdot v_i(g)}{v_i(A_i)}
\le \frac{v_\ell(g)}{v_\ell(X_\ell)-v_\ell(g)} 
\Longleftrightarrow
\frac{(1-\delta)\cdot v_i(g)}{v_i(A_i)}
\le \frac{v_\ell(g)}{v_\ell(X_\ell)}\cdot \left(1+\frac{(1-\delta)\cdot v_i(g)}{v_i(A_i)}\right).
\end{align*}
By the definition of $g_{\max}$, we further have that
\begin{align*}
\frac{(1-\delta)\cdot v_i(g)}{v_i(A_i)}
&\le \frac{v_\ell(g)}{v_\ell(X_\ell)}\cdot \left(1+\frac{(1-\delta)\cdot v_i(g_{\max})}{v_i(A_i)}\right).
\end{align*}
Summing over all goods in $X_\ell$, we obtain
\begin{align*}
\frac{(1-\delta)\cdot v_i(X_\ell)}{v_i(A_i)}
\le1+\frac{(1-\delta)\cdot v_i(g_{\max})}{v_i(A_i)}
\Longleftrightarrow
(1-\delta)\cdot v_i(X_\ell\setminus\{g_{\max}\})
\le v_i(A_i)\,.
\end{align*}
Now consider any non-empty proper subset $D\subset X_\ell$. By \Cref{lem:scaling}(a), we have
\[
v_\ell(D)\ge
\frac{|D|(\gamma_k-1)}{\gamma_k}\cdot v_\ell(X_\ell)\,.
\]
Thus, by summing the inequality of \Cref{lem:scaling}(b) over all goods in $X_\ell\setminus D$, we obtain
\begin{align*}
\frac{(1-\delta)\cdot v_i(X_\ell\setminus D)}{v_i(A_i)}
&\le\sum_{g\in X_\ell\setminus D}
\frac{v_\ell(g)}{v_\ell(X_\ell)-v_\ell(g)}\\
&\le\frac{v_\ell(X_\ell)-v_\ell(D)}{v_\ell(D)}\\
&\le\frac{\gamma_k}{|D|(\gamma_k-1)}-1\,,
\end{align*}
where the second inequality holds since $D\subseteq X_\ell\setminus\{g\}$ for every $g\in X_\ell\setminus D$. For $|D|=k$ (if $|X_\ell|\le k$, the EF$k$X condition holds trivially), since $k\gamma_k^2-\gamma_k-k=0$, this implies that
\[
(1-\delta)\cdot v_i(X_\ell\setminus D)
\le\gamma_k\cdot v_i(A_i)\,.
\]
Similarly, for $|D|=1$, we obtain
\[
(1-\delta)\cdot v_i(X_\ell\setminus D)
\le\frac{1}{\gamma_k-1}\cdot v_i(A_i)\,.
\]
\end{itemize}
Combining the bounds for touched and untouched bundles, we conclude that $\mathcal A$ is $(1-\delta)$-EF1 and $(1-\delta)/\gamma_k$-EF$k$X. Furthermore, since $\gamma_k\le\phi$, and thus $\gamma_k-1\le1/\gamma_k$, the EFX approximation factor is determined by the bound for untouched bundles, and thus $\mathcal A$ is also $(1-\delta)(\gamma_k-1)$-EFX.

It remains to analyze the running time of the algorithm. Let $B$ be the maximum bit length of the numerator or denominator of any value $v_i(g)$. The penalized Nash welfare of the initial allocation is at least $2^{-nB}$, since every agent is assigned a singleton of positive value. In addition, the penalized Nash welfare of any positive partial allocation is at most $(m2^B)^n$. Since each improving operation increases the penalized Nash welfare by a factor greater than $1+\varepsilon$, the number of such operations is at most
\[
\frac{n\ln m+2nB\ln 2}{\ln(1+\varepsilon)}
=O\left(\frac{n(B+\ln m)}{\varepsilon}\right).
\]
By the choice of $\varepsilon=\delta/(10k)$ and the assumption that $k\le m$, this bound is polynomial in the input size and $1/\delta$. Since $\gamma_k$ is a root of $kx^2-x-k$, each operation can be tested exactly in polynomial time. Finally, finding a positive singleton matching and applying ECE also take polynomial time.
\end{proof}

Recall that the ApproximateEF$k$X algorithm of \citet{FilosRatsikasKW26} achieves an EF$k$X approximation factor of $(k+1)/(k+2)$ for every $k\ge2$, while its EF1 approximation factor is at most $(k+1)/(k(k+2))$, as shown in \Cref{app:frkw}. By choosing $\delta$ appropriately, our algorithm improves upon both of these fairness guarantees.

\begin{corollary}\label{cor:benchmark}
For every $k\ge2$ and rational $0<\delta<1-\gamma_k (k+1)/(k+2)$, \Cref{alg:polynomial} achieves strictly better EF1 and EF$k$X guarantees than the ApproximateEF$k$X algorithm. In particular, choosing $\delta=1/(20k)$ yields both improvements in polynomial time, even when $k$ is part of the input.
\end{corollary}

\begin{proof}
By \Cref{thm:polynomial}, if $0<\delta<1-\gamma_k\cdot(k+1)/(k+2)$, then
\[
\frac{1-\delta}{\gamma_k}>\frac{k+1}{k+2}
\quad\text{and}\quad
1-\delta>\gamma_k\cdot\frac{k+1}{k+2}>\frac{k+1}{k(k+2)}\,,
\]
where the last inequality holds since $\gamma_k>1\ge1/k$. Thus, our algorithm improves upon both the EF1 and EF$k$X guarantees of the ApproximateEF$k$X algorithm.
To show that $\delta=1/(20k)$ lies in this interval, observe that, for every $k\ge2$, using the inequality $\sqrt{1+x}<1+x/2$ for every $x>0$, we have
\[
\gamma_k
=\frac{1+\sqrt{4k^2+1}}{2k}
=\frac{1}{2k}+\sqrt{1+\frac{1}{4k^2}}
<1+\frac{1}{2k}+\frac{1}{8k^2}
<1+\frac{3}{5k}\,,
\]
where the last inequality holds since $k\ge2$. Hence,
\begin{align*}
1-\gamma_k\cdot\frac{k+1}{k+2}
>1-\left(1+\frac{3}{5k}\right)\cdot\frac{k+1}{k+2}
=\frac{2k-3}{5k(k+2)}
\ge\frac{1}{20k}\,,
\end{align*}
where the last inequality is equivalent to $k\ge2$, with equality for $k=2$. Finally, since $1/\delta=20k\le20m$, the polynomial running time follows from \Cref{thm:polynomial}.
\end{proof}

Although the fairness guarantees of the threshold search can be made arbitrarily close to those of the exact algorithm by choosing $\delta$ sufficiently small, the loss of exact EF1 is not merely due to our analysis. As an example, consider an instance with two agents $i$ and $j$, and three goods $g_0,g_1,g_2$. The agents have the following singleton values for the goods:
\[
\begin{array}{c|ccc}
  & g_0 & g_1 & g_2\\ \hline
i & 1 & 1+2\varepsilon & 1+2\varepsilon\\
j & 0 & 1/2 & 1/2
\end{array}
\]
Suppose that the algorithm starts from the matching that assigns $g_0$ to agent $i$ and $g_1$ to agent $j$. Since $\varepsilon = \delta/(10k)<1/10$ and $\gamma_k\le\phi$, adding $g_2$ to the bundle of agent $j$ would increase the penalized Nash welfare by a factor of
\[
\frac{2}{\gamma}
=\frac{2}{(1+\varepsilon)\gamma_k}
> \frac{20}{11\cdot \phi}
>1+\varepsilon\,.
\]
Hence, the algorithm may perform this operation (adding $g_2$ to the bundle of agent $i$ would also qualify). In the resulting allocation, the pool is empty, so no \ADD{} operation is possible, and agent $i$ has a singleton bundle. Transferring either good from $X_j$ to $X_i$ would change the penalized Nash welfare by a factor of exactly $(2+2\varepsilon)\cdot\frac{1}{2}=1+\varepsilon$, which does not exceed the threshold, while dropping either good from $X_j$ would change the penalized Nash welfare by a factor of $\gamma/2<1$. Hence, no other operation increases the penalized Nash welfare by a factor strictly larger than $1+\varepsilon$, and the local search terminates. Since the pool is empty, ECE returns this allocation unchanged. After removing either good from the bundle of agent $j$, agent $i$ has value $1+2\varepsilon$ for the remaining good, whereas $v_i(X_i)=1$. Thus, the allocation is not $\rho$-EF1 for any $\rho>1/(1+2\varepsilon)$.

This example motivates the design of a different polynomial-time algorithm that guarantees exact EF1 while improving upon the best previously known EF$k$X approximation factor achievable in polynomial time together with EF1. We present such an algorithm, based on layered drafting, in the next section.

%%%%%%%%%%%%%%%%%%%%%%%%%%%%%%%%%%%%%%%%%%%%%%%%%%%%%%%%%%%%%%%%%%
%%%%%%%%%%%%%%%%%%%%%%%%%%%%%%%%%%%%%%%%%%%%%%%%%%%%%%%%%%%%%%%%%%
\section{Layered Drafting with Exact EF1}\label{sec:layered}
%%%%%%%%%%%%%%%%%%%%%%%%%%%%%%%%%%%%%%%%%%%%%%%%%%%%%%%%%%%%%%%%%%
%%%%%%%%%%%%%%%%%%%%%%%%%%%%%%%%%%%%%%%%%%%%%%%%%%%%%%%%%%%%%%%%%%

We now present a polynomial-time algorithm that improves upon the best previously known EF$k$X guarantee achievable in polynomial time together with \emph{exact} EF1. Our algorithm builds on Draft-and-Eliminate \citep{AmanatidisMN20}, which runs a single round of Round Robin and then allows some agents to select a second initial good before completing the allocation using ECE. We extend this idea by partitioning the agents into three classes, depending on how the value of their initially assigned good compares to that of the available unassigned goods, and allowing the agents in each class to select a different number of additional goods.

\subsection{The Algorithm}\label{sec:layered-algorithm}
If $m\le n$, we can trivially obtain an allocation that is both EF1 and EF$k$X by assigning the goods to distinct agents. 
Hence, we assume that $m>n$. Unlike the penalized Nash welfare algorithms, layered drafting does not require the instance to admit a positive matching. The algorithm proceeds in three phases (see \Cref{alg:layered}). In the first phase, we assign a single good to each agent and partition the agents into three classes $C_1$, $C_2$, and $C_3$. In the second phase, the agents select additional goods according to the class they belong to. In the third phase, we complete the resulting partial allocation using ECE.

\medskip
\noindent 
{\bf Initial assignment phase.}
%\paragraph{Initial assignment phase.}
Initially, all goods are unassigned and all three classes are empty. We repeatedly consider an agent who has not yet been assigned a good and decide whether to assign her favorite unassigned good or a good currently assigned to another agent. The idea is that if the agent has a sufficiently high value for an already assigned good relative to her favorite unassigned good, then we allow her to take that good but restrict the number of additional goods she can select during the drafting phase. To this end, we use two thresholds $\theta\in[k,+\infty)$ and $\lambda\in(1,\theta)$ whose best values will be determined by the analysis of the algorithm.

Let $h_j$ denote the good currently assigned to agent $j$, if any. For an agent $i$ who has not yet been assigned a good, let $g$ be her favorite unassigned good. We distinguish between the following three cases.
\begin{itemize}[leftmargin=20pt]
\item \textbf{Case 1.} If there exists an agent $j\in C_2\cup C_3$ such that $v_i(h_j)>\theta\cdot v_i(g)$, we choose such an agent $j$ with maximum $v_i(h_j)$, assign $h_j$ to agent $i$, place $i$ in $C_1$, and remove $j$ from her current class.

\item \textbf{Case 2.} Otherwise, if there exists an agent $j\in C_3$ such that $v_i(h_j)>\lambda\cdot v_i(g)$, we choose such an agent $j$ with maximum $v_i(h_j)$, assign $h_j$ to agent $i$, place $i$ in $C_2$, and remove $j$ from $C_3$.

\item \textbf{Case 3.} Otherwise, we assign $g$ to agent $i$ and place $i$ in $C_3$.
\end{itemize}
In the first two cases, agent $j$ is left without a good and can thus be considered again in a subsequent iteration. The phase terminates when every agent has been assigned a good.

\medskip
\noindent 
{\bf Drafting phase.}
%\paragraph{Drafting phase.}
The agents in $C_1$ are not assigned any additional goods, while those in $C_2$ and $C_3$ are allowed to choose up to $k-1$ and $k$ additional goods, respectively, in reverse order of their last assignments within each class during the initial assignment phase. More precisely, let the \emph{timestamp} $t_i$ of agent $i$ be the iteration in which she was assigned her last good during the initial assignment phase. We perform $k-1$ rounds in which the agents in $C_3$, followed by those in $C_2$, choose their favorite unassigned goods. Within each class, the agents choose goods in decreasing order of their timestamps. Finally, the agents in $C_3$ participate in one additional round in the same order. The drafting phase terminates immediately if there are no unassigned goods left.

\medskip
\noindent 
{\bf Completion phase.}
%\paragraph{Completion phase.}
Let $\mathcal X$ be the partial allocation obtained at the end of the drafting phase. We complete $\mathcal X$ using ECE to obtain the allocation $\mathcal A$.
\medskip

\begin{algorithm}[htbp]
\caption{Layered drafting}\label{alg:layered}
\noindent\textbf{Input.} An instance with non-negative rational additive valuations, $k\ge2$, and thresholds $\theta\in[k,+\infty)$ and $\lambda\in(1,\theta)$.\par
\noindent\textbf{Output.} A complete allocation $\mathcal A$.\par
\begin{algorithmsteps}
\item \textbf{if} $m\le n$ \textbf{then}
  \item \hspace*{1em}Assign all goods to distinct agents and \textbf{return} the allocation.
\item \textbf{end if}
\item Set $k\gets\min\{k,m\}$;\quad $Q\gets N$;\quad $P\gets M$;\quad $C_1,C_2,C_3\gets\varnothing$;\quad $\tau\gets0$.
\item \textbf{while} $Q\ne\varnothing$ \textbf{do}
  \item \hspace*{1em}Choose $i\in Q$.
  \item \hspace*{1em}Set $\tau\gets\tau+1$;\quad $t_i\gets\tau$.
  \item \hspace*{1em}Let $g$ be the favorite unassigned good of agent $i$.
  \item \hspace*{1em}\textbf{if} there exists $j\in C_2\cup C_3$ such that $v_i(h_j)>\theta\cdot v_i(g)$ \textbf{then}
    \item \hspace*{2em}Choose such an agent $j$ with maximum $v_i(h_j)$.
    \item \hspace*{2em}$h_i\gets h_j$.
    \item \hspace*{2em}Remove the assignment of agent $j$ and $j$ from her current class.
    \item \hspace*{2em}$C_1\gets C_1\cup\{i\}$;\quad $Q\gets(Q\setminus\{i\})\cup\{j\}$.
  \item \hspace*{1em}\textbf{else if} there exists $j\in C_3$ such that $v_i(h_j)>\lambda\cdot v_i(g)$ \textbf{then}
    \item \hspace*{2em}Choose such an agent $j$ with maximum $v_i(h_j)$.
    \item \hspace*{2em}$h_i\gets h_j$.
    \item \hspace*{2em}Remove the assignment of agent $j$.
    \item \hspace*{2em}$C_3\gets C_3\setminus\{j\}$;\quad $C_2\gets C_2\cup\{i\}$;\quad $Q\gets(Q\setminus\{i\})\cup\{j\}$.
  \item \hspace*{1em}\textbf{else}
    \item \hspace*{2em}$h_i\gets g$;\quad $P\gets P\setminus\{g\}$;\quad $C_3\gets C_3\cup\{i\}$;\quad $Q\gets Q\setminus\{i\}$.
  \item \hspace*{1em}\textbf{end if}
\item \textbf{end while}
\item Set $X_i\gets\{h_i\}$ for every agent $i\in N$.
\item Order the agents within $C_3$ and $C_2$ by decreasing timestamps.
\item \textbf{for} $r=1,\ldots,k$ \textbf{do}
  \item \hspace*{1em}Consider the agents in $C_3$, followed by those in $C_2$ if $r<k$, according to their respective orders.
  \item \hspace*{1em}For each such agent $i$:
    \item \hspace*{2em}\textbf{if} $P=\varnothing$ \textbf{then return} $\mathcal X$.
    \item \hspace*{2em}Let $g$ be the favorite unassigned good of agent $i$.
    \item \hspace*{2em}$X_i\gets X_i\cup\{g\}$;\quad $P\gets P\setminus\{g\}$.
\item \textbf{end for}
\item \textbf{return} $\ECE(\mathcal X,P)$.
\end{algorithmsteps}
\end{algorithm}

As we show in \Cref{lem:association}, the initial assignment phase terminates after at most $3n$ iterations, each requiring a polynomial number of comparisons. Furthermore, since we can assume that $k\le m$, the drafting phase runs in polynomial time, as does ECE. Therefore, the algorithm runs in polynomial time.

\subsection{Properties of the Initial Assignment Phase}\label{sec:layered-association}
Throughout the initial assignment phase, $Q$ consists of the agents who have not been assigned a good, while $C_1$, $C_2$, and $C_3$ form a partition of the remaining agents. No two agents are assigned the same good, and the pool $P$ can only shrink. An important property of this phase is that whenever a good is reassigned, it moves to an agent in a class with a strictly smaller index. In particular, a good assigned to an agent in $C_1$ cannot be reassigned, while a good assigned to an agent in $C_2$ can only be reassigned to an agent that will be placed in $C_1$. Using these properties, we can establish that the initial assignment phase terminates after a linear number of iterations and derive bounds on the values of assigned and unassigned goods. These bounds hold regardless of how agents are chosen and ties are broken in \Cref{alg:layered}.

\begin{lemma}\label{lem:association}
The initial assignment phase terminates after at most $3n$ iterations. Let $h_i$ be the good assigned to agent $i$ and $P_0$ be the set of unassigned goods at the end of this phase. For every agent $i\in N$ and every good $g\in P_0$,
\[
v_i(g) \le
\begin{cases}
v_i(h_i)/\theta, & \text{if } i\in C_1;\\
v_i(h_i)/\lambda, & \text{if } i\in C_2;\\
v_i(h_i), & \text{if } i\in C_3.
\end{cases}
\]
Furthermore, for every pair of distinct agents $i\in N$ and $j\in N\setminus C_1$,
\[
v_i(h_j)\le
\begin{cases}
v_i(h_i), & \text{if } i\in C_1,\ j\in C_2\cup C_3;\\
v_i(h_i), & \text{if } i\in C_2,\ j\in C_3;\\
\theta\cdot v_i(h_i), & \text{if } i\in C_3,\ j\in C_2;\\
v_i(h_i), & \text{if } i,j\in C_3,\ t_i<t_j;\\
\lambda\cdot v_i(h_i), & \text{if } i,j\in C_3,\ t_i>t_j;\\
v_i(h_i), & \text{if } i,j\in C_2,\ t_i<t_j;\\
(\theta/\lambda)\cdot v_i(h_i), & \text{if } i,j\in C_2,\ t_i>t_j.
\end{cases}
\]
\end{lemma}

\begin{proof}
We first show that the initial assignment phase terminates after at most $3n$ iterations. Whenever $Q\ne\varnothing$, at most $n-1$ goods have been assigned, and thus, since $m>n$, there is at least one good in the pool. Recall that once a good is assigned to an agent, it never returns to the pool, and every reassignment moves the good to an agent in a class with a strictly smaller index. 
Since at most $n$ goods can be assigned during this phase and each of them can be reassigned at most twice, the total number of iterations is at most $3n$.

We next bound the values of the goods that remain in the pool at the end of the initial assignment phase. For every agent $i\in N$, let $f_i$ be the value of her favorite unassigned good at iteration $t_i$. By the assignment rule at iteration $t_i$, we have
\[
v_i(h_i)
\begin{cases}
> \theta\cdot f_i, & \text{if } i\in C_1;\\
> \lambda\cdot f_i, & \text{if } i\in C_2;\\
= f_i, & \text{if } i\in C_3.
\end{cases}
\] 
Since the pool can only shrink, we have $v_i(g)\le f_i$ for every $g\in P_0$, and the desired bounds follow.

We now bound the values of the assigned goods. Consider two distinct agents $i\in N$ and $j\in N\setminus C_1$. If $h_j$ was in the pool immediately before iteration $t_i$, then $v_i(h_j)\le f_i\le v_i(h_i)$. Otherwise, since $j\notin C_1$ at the end of the initial assignment phase and goods assigned to agents in $C_1$ cannot be reassigned, $h_j$ must have been assigned to an agent in $C_2\cup C_3$ immediately before iteration $t_i$. Furthermore, since every reassignment moves a good to an agent in a class with a strictly smaller index, if $h_j$ was already assigned to an agent in the class to which $j$ ultimately belongs, then that agent must have been $j$. Moreover, $j$ kept $h_j$ until the end of the phase, since a good that leaves this class never returns to it, and thus $t_j<t_i$.
We distinguish between the following cases.
\begin{itemize}
\item \textbf{$i\in C_a$ and $j\in C_b$ with $a<b$.}
If $h_j$ was already assigned immediately before iteration $t_i$, then it was assigned to an agent in a class with index at least $b$, and thus strictly larger than $a$. Since at iteration $t_i$ agent $i$ was assigned her favorite good among those assigned to agents in classes with index larger than $a$, we have $v_i(h_j)\le v_i(h_i)$.
Indeed, in Case~1 (resp.\ Case~2), the good assigned to agent $i$ maximizes $v_i$ among the goods held by agents in $C_2\cup C_3$ (resp.\ $C_3$) of value larger than $\theta\cdot f_i$ (resp.\ $\lambda\cdot f_i$), and every good of larger value also exceeds this threshold.

\item \textbf{$i\in C_3$ and $j\in C_2$.}
Since agent $i$ was placed in $C_3$, the condition of Case 1 was not satisfied at iteration $t_i$. Thus, agent $i$ had value at most $\theta\cdot f_i$ for every good assigned to an agent in $C_2\cup C_3$ immediately before iteration $t_i$. Hence, $v_i(h_j)\le\theta\cdot f_i=\theta\cdot v_i(h_i)$.

\item \textbf{$i,j\in C_3$.}
If $h_j$ was already assigned immediately before iteration $t_i$, then it was assigned to $j$. Since the condition of Case 2 was not satisfied at iteration $t_i$, we have $v_i(h_j)\le\lambda\cdot f_i=\lambda\cdot v_i(h_i)$. In particular, if $t_i<t_j$, then $h_j$ was still in the pool at iteration $t_i$, and thus the stronger bound $v_i(h_j)\le f_i=v_i(h_i)$ holds.

\item \textbf{$i,j\in C_2$.}
If $h_j$ was still in the pool immediately before iteration $t_i$, then $v_i(h_j)\le f_i\le v_i(h_i)$. If it was assigned to an agent in $C_3$, then $v_i(h_j)\le v_i(h_i)$, since agent $i$ received her favorite good among those held by agents in $C_3$, as in the first case. 
Otherwise, $h_j$ was assigned to $j$. Since the condition of Case 1 was not satisfied at iteration $t_i$, we have $v_i(h_j)\le\theta\cdot f_i$. Furthermore, since agent $i$ was placed in $C_2$, we have $v_i(h_i)>\lambda\cdot f_i$. Combining these inequalities, we obtain
\[
v_i(h_j)\le\theta\cdot f_i
<\frac{\theta}{\lambda}\cdot v_i(h_i)\,.
\]
Since the latter case is possible only if $t_j<t_i$, the stronger bound $v_i(h_j)\le v_i(h_i)$ holds whenever $t_i<t_j$.
\end{itemize}
The proof is now complete.
\end{proof}

\subsection{Fairness of the Drafted Allocation}\label{sec:layered-partial}

We now analyze the fairness guarantees of the partial allocation $\mathcal X$ obtained at the end of the drafting phase. Let $P_1$ be the pool at the end of this phase. Besides establishing the fairness guarantees of $\mathcal X$, we bound the values of the goods in $P_1$, which will be useful when analyzing the completion of the allocation using ECE.

\begin{lemma}\label{lem:layered-partial}
The partial allocation $\mathcal X$ obtained at the end of the drafting phase is EF1 and $1/\lambda$-EF$k$X. Furthermore, for every agent $i\in N$ and every good $g\in P_1$, we have
\[
v_i(g)\le
\begin{cases}
v_i(X_i)/\theta, & \text{if } i\in C_1;\\
v_i(X_i)/(\lambda+k-1), & \text{if } i\in C_2;\\
v_i(X_i)/(k+1), & \text{if } i\in C_3.
\end{cases}
\]
\end{lemma}

\begin{proof}
We first show that $\mathcal X$ is EF1. Consider two distinct agents $i,j\in N$. Since the EF1 condition holds trivially if $|X_j|=1$, we can assume that $|X_j|\ge2$, and thus $j\in C_2\cup C_3$. 
If $i\in C_1$, then $|X_j\setminus\{h_j\}|\le k$ and $X_j\setminus\{h_j\}\subseteq P_0$. By \Cref{lem:association}, we have $v_i(g)\le v_i(h_i)/\theta$ for every good $g\in P_0$. Hence, since $\theta\ge k$,
\[
v_i(X_j\setminus\{h_j\})
\le\frac{k}{\theta}\cdot v_i(h_i)
\le v_i(h_i)=v_i(X_i)\,.
\]
Suppose now that $i\in C_2\cup C_3$. Recall that the drafting phase proceeds in a round-robin manner, with agents in $C_3$ preceding those in $C_2$, and agents within each class choosing goods in decreasing order of their timestamps. Let $g_r(i)$ be the good chosen by agent $i$ in round $r$, whenever such a good exists. We distinguish between two cases depending on the relative order of agents $i$ and $j$.
We say that agent $i$ \textit{precedes} agent $j$ if $i$ chooses before $j$ in every round in which both participate, and that $i$ \textit{follows} $j$ otherwise. If agent $i$ precedes agent $j$, then $i$ participates in every round in which $j$ participates, since agents in $C_3$ participate in all rounds, and if $i\in C_2$, then also $j\in C_2$.
\begin{itemize}
\item If agent $i$ precedes agent $j$, then whenever $j$ chooses a good $g_r(j)$, agent $i$ has already chosen a good $g_r(i)$ from a pool containing $g_r(j)$. Thus, $v_i(g_r(j))\le v_i(g_r(i))$ for every such round $r$, and consequently $v_i(X_j\setminus\{h_j\})\le v_i(X_i)$.

\item If agent $i$ follows agent $j$, then either $i\in C_2$ and $j\in C_3$, or both agents belong to the same class and $t_i<t_j$. In either case, by \Cref{lem:association}, we have $v_i(h_j)\le v_i(h_i)$. Furthermore, whenever agent $j$ chooses a good $g_{r+1}(j)$, agent $i$ has already chosen a good $g_r(i)$ from a pool containing $g_{r+1}(j)$.
Note that agent $i$ chose a good in round $r$, since $r\le k-1$ and the pool was non-empty at that time.
Thus, $v_i(g_{r+1}(j))\le v_i(g_r(i))$ for every such round $r$. Consequently, $v_i(X_j\setminus\{g_1(j)\})\le v_i(X_i)$.
\end{itemize}
Therefore, $\mathcal X$ is EF1.

We next show that $\mathcal X$ is $1/\lambda$-EF$k$X. Recall that agents in $C_1$, $C_2$, and $C_3$ receive at most $1$, $k$, and $k+1$ goods, respectively. Thus, the EF$k$X condition holds trivially for all bundles except those of agents in $C_3$ that contain exactly $k+1$ goods. For every such agent $j$ and every subset $D\subseteq X_j$ with $|D|=k$, we have $|X_j\setminus D|=1$. Consider any agent $i\ne j$. Since $X_j\setminus\{h_j\}\subseteq P_0$, by \Cref{lem:association}, we have:
\begin{itemize}
    \item If $i\in C_1\cup C_2$, then $v_i(h_j)\le v_i(h_i)$ and $v_i(g)\le v_i(h_i)$ for every good $g\in X_j\setminus\{h_j\}$.
    \item If $i\in C_3$, then $v_i(h_j)\le\lambda\cdot v_i(h_i)$ and $v_i(g)\le v_i(h_i)$ for every good $g\in X_j\setminus\{h_j\}$.
\end{itemize}
Therefore, in either case, for every subset $D\subseteq X_j$ with $|D|=k$, we have $v_i(X_j\setminus D)\le\lambda\cdot v_i(h_i)\le\lambda\cdot v_i(X_i)$. Consequently, $\mathcal X$ is $1/\lambda$-EF$k$X.

Finally, consider any good $g\in P_1$. Since $g$ remains unallocated at the end of the drafting phase, every agent in $C_2$ has chosen $k-1$ goods and every agent in $C_3$ has chosen $k$ goods during this phase. Furthermore, the value of agent $i$ for each good she chose during the drafting phase is at least $v_i(g)$, since $g$ was available whenever she chose a good. 
Since $P_1\subseteq P_0$, combining this observation with the first display of \Cref{lem:association}, we obtain the following bounds:
\begin{itemize}
\item If $i\in C_1$, then
\[
v_i(X_i)=v_i(h_i)\ge\theta\cdot v_i(g)\,.
\]

\item If $i\in C_2$, then
\begin{align*}
v_i(X_i)
=v_i(h_i)+\sum_{r=1}^{k-1}v_i(g_r(i))
\ge\lambda\cdot v_i(g)+(k-1)\cdot v_i(g)
=(\lambda+k-1)\cdot v_i(g)\,.
\end{align*}

\item If $i\in C_3$, then
\begin{align*}
v_i(X_i)
=v_i(h_i)+\sum_{r=1}^{k}v_i(g_r(i))
\ge v_i(g)+k\cdot v_i(g)
=(k+1)\cdot v_i(g)\,.
\end{align*}
\end{itemize}
This completes the proof.
\end{proof}

\subsection{Completion and the Choice of Thresholds}\label{sec:layered-completion}
We now analyze the fairness guarantees of the complete allocation obtained by applying ECE to the partial allocation $\mathcal X$ and the pool $P_1$. We first establish these guarantees in terms of the thresholds $\theta$ and $\lambda$, and then determine the values of the thresholds that maximize the EF$k$X guarantee.

\begin{theorem}\label{thm:layered}
For every $k\ge2$ and every pair of thresholds $\theta\ge k$ and $\lambda\in(1,\theta)$, \Cref{alg:layered} computes a complete allocation that is EF1 and $\alpha$-EF$k$X, where
\[
\alpha=\min\left\{
\frac{1}{\lambda},
\frac{\theta}{\theta+1},
\frac{\lambda+k-1}{\lambda+k},
\frac{k+1}{k+2}
\right\}.
\]
\end{theorem}

\begin{proof}
If $m\le n$, then every bundle of the allocation computed by the algorithm contains at most one good, and thus the allocation is both EF1 and EF$k$X. We therefore assume that $m>n$. Let $\mathcal A$ be the complete allocation obtained by applying ECE to $\mathcal X$ and $P_1$. Since $\mathcal X$ is EF1 by \Cref{lem:layered-partial}, \Cref{lem:ece-ef1} implies that the allocation $\mathcal A$ is also EF1. To show that $\mathcal A$ is $\alpha$-EF$k$X, first recall that ECE does not decrease the value of any agent for her own bundle, and thus $v_i(A_i)\ge v_i(X_i)$ for every agent $i\in N$. Consider two distinct agents $i,j\in N$ and any $D\subseteq A_j$ with $|D|=\min\{k,|A_j|\}$.

If $A_j$ is untouched (i.e., no good was added to $A_j$ during ECE), then $A_j=X_\ell$ for some agent $\ell\in N$. If $\ell=i$, then $v_i(A_j\setminus D)\le v_i(X_i)\le v_i(A_i)$. Otherwise, since $\mathcal X$ is $1/\lambda$-EF$k$X by \Cref{lem:layered-partial}, we have
\[
v_i(A_j\setminus D)
\le\lambda\cdot v_i(X_i)
\le\lambda\cdot v_i(A_i)\,.
\]
If $A_j$ is touched, then, by \Cref{lem:layered-partial}, the assumption of \Cref{lem:last-insertion} holds with $\beta=1/\min\{\theta,\lambda+k-1,k+1\}$. Hence,
\begin{align*}
v_i(A_j\setminus D)
\le v_i(A_j)
%=v_i(A_j\setminus\{g^*\})+v_i(g^*)
\le\left(1+\frac{1}{\min\{\theta,\lambda+k-1,k+1\}}\right)
\cdot v_i(A_i)\,.
\end{align*}
Therefore, $\mathcal A$ is $\alpha$-EF$k$X for
\begin{align*}
\alpha
&=\min\left\{
\frac{1}{\lambda},
\frac{1}{1+1/\min\{\theta,\lambda+k-1,k+1\}}
\right\}\\
&=\min\left\{
\frac{1}{\lambda},
\frac{\theta}{\theta+1},
\frac{\lambda+k-1}{\lambda+k},
\frac{k+1}{k+2}
\right\},
\end{align*}
where the second equality holds since $x/(x+1)$ is increasing in $x$.
\end{proof}

We next determine the best values for the parameters $\theta$ and $\lambda$ to maximize the EF$k$X guarantee of \Cref{thm:layered}.

\begin{corollary}\label{cor:layered}
For every $k\ge2$, let $\theta^*=(k+\sqrt{k^2+4})/2$ and $\lambda^*=1+1/\theta^*$. The EF$k$X guarantee of \Cref{thm:layered} is maximized by setting $\lambda=\lambda^*$ and $\theta\ge\theta^*$. With these thresholds, \Cref{alg:layered} computes a complete allocation that is EF1 and $(k+\sqrt{k^2+4}-2)/(2k)$-EF$k$X.
\end{corollary}

\begin{proof}
By \Cref{thm:layered}, for any choice of thresholds $\theta$ and $\lambda$, the EF$k$X guarantee is at most
\[
\min\left\{\frac{1}{\lambda},\frac{\lambda+k-1}{\lambda+k}\right\}.
\]
The first term is decreasing and the second is increasing in $\lambda$, and they coincide when
\[
\lambda+k=\lambda(\lambda+k-1)\,,
\quad\text{i.e.,}\quad
\lambda^2+(k-2)\lambda-k=0\,.
\]
Let $\lambda^*$ be the positive root of this equation and $\theta^*=\lambda^*+k-1$. Then the equation reads $\lambda^*\theta^*=\theta^*+1$, i.e., $\lambda^*=1+1/\theta^*$, and substituting this into $\theta^*=\lambda^*+k-1$ yields $(\theta^*)^2-k\theta^*-1=0$. Hence,
\[
\theta^*=\frac{k+\sqrt{k^2+4}}{2}\,,
\]
$k<\theta^*<k+1$, and $1<\lambda^*<2<\theta^*$. It follows that the EF$k$X guarantee is at most $1/\lambda^*$ for every choice of thresholds. Conversely, for $\lambda=\lambda^*$ and every $\theta\ge\theta^*$, we have
\[
\frac{\theta}{\theta+1}
\ge\frac{\theta^*}{\theta^*+1}
=\frac{\lambda^*+k-1}{\lambda^*+k}
=\frac{1}{\lambda^*}
\]
and, since $\theta^*<k+1$, also $(k+1)/(k+2)>\theta^*/(\theta^*+1)$. Hence, the guarantee of \Cref{thm:layered} equals $1/\lambda^*$. Finally, $(\theta^*)^2-k\theta^*-1=0$ implies $(\theta^*-1)(\theta^*+1)=k\theta^*$, and thus
\[
\frac{1}{\lambda^*}
=\frac{\theta^*}{\theta^*+1}
=\frac{\theta^*-1}{k}
=\frac{k+\sqrt{k^2+4}-2}{2k}\,,
\]
completing the proof.
\end{proof}

The threshold $\theta$ affects the EF$k$X guarantee of \Cref{thm:layered} only through the term $\theta/(\theta+1)$, and thus every $\theta\ge\theta^*$ is optimal in this respect. We nevertheless choose $\theta=\theta^*$, the smallest optimal threshold, since the EFX and GMMS guarantees of layered drafting established in \Cref{app:layered} are $1/\theta$. Since $\theta^*>k$, the EF$k$X guarantee $\theta^*/(\theta^*+1)$ of \Cref{cor:layered} is strictly larger than $k/(k+1)$. Thus, layered drafting improves upon the EF$k$X guarantee of Round Robin followed by ECE, while retaining EF1 and polynomial running time.

%%%%%%%%%%%%%%%%%%%%%%%%%%%%%%%%%%%%%%%%%%%%%%%%%%%%%%%%%%%%%%%%%%
%%%%%%%%%%%%%%%%%%%%%%%%%%%%%%%%%%%%%%%%%%%%%%%%%%%%%%%%%%%%%%%%%%
\section{Conclusion}\label{sec:discussion}
%%%%%%%%%%%%%%%%%%%%%%%%%%%%%%%%%%%%%%%%%%%%%%%%%%%%%%%%%%%%%%%%%%
%%%%%%%%%%%%%%%%%%%%%%%%%%%%%%%%%%%%%%%%%%%%%%%%%%%%%%%%%%%%%%%%%%
In this paper, we studied the extent to which approximate EF$k$X can be achieved together with EF1 for additive valuations. We improved upon the best known approximation guarantees for EF$k$X, for every $k\ge2$, using a local search algorithm based on \textit{penalized Nash welfare}. We presented a variant of this algorithm that runs in polynomial time at the expense of an arbitrarily small loss in both guarantees. Finally, we introduced layered drafting, a polynomial-time algorithm that achieves EF1 and a stronger approximation of EF$k$X than previously known algorithms that guarantee EF1.

An open question is whether the EF$k$X guarantee of the exact penalized Nash welfare search can be attained or approached in polynomial time while retaining exact EF1. 
Although computing a partial allocation that globally maximizes the penalized Nash welfare is strongly NP-hard for every fixed penalty in $(1,3/2)$, and thus for $\gamma_k$ with $k\ge 2$ (\Cref{app:hardness}), it remains open whether a local optimum with penalty $\gamma_k$ can be computed in polynomial time, or whether this local search problem is PLS-hard \citep{JohnsonPY88}.

More generally, it remains open whether EF1 and EF$k$X can always be satisfied simultaneously for $k\ge2$. The existence of EFX allocations would settle this question positively, but the question may be easier. Still, already for $k=2$ and general additive valuations, the existence of EF2X allocations alone is known only for up to four agents \citep{AshuriGS25}.
The examples in \Cref{app:sharpness} identify two sources of loss in the guarantees of the exact penalized Nash welfare search, one associated with untouched bundles and the other with touched bundles. In particular, a stronger guarantee for touched bundles could allow us to use a larger penalty, thereby improving the approximation guarantees in terms of both EF$k$X and EFX.

\section*{Acknowledgments}
This work has been partially supported by project MIS 5154714 of the National Recovery and Resilience Plan Greece 2.0 funded by the European Union under the NextGenerationEU Program.

\paragraph{Use of Generative AI.} During the preparation of this paper, we used large language models (ChatGPT by OpenAI and Claude by Anthropic) to explore research directions, develop and refine mathematical arguments, identify gaps in proofs, search the literature, and improve the presentation. All statements and proofs were verified by the authors, who take full responsibility for the correctness, originality, and integrity of the paper.

\bibliography{references}

\clearpage

\appendix
\crefalias{section}{appendix}

%%%%%%%%%%%%%%%%%%%%%%%%%%%%%%%%%%%%%%%%%%%%%%%%%%%%%%%%%%%%%%%%%%%%%%%%%%%%%%%%%%%%%%%%%%
\section{Reduction to Instances with a Positive Matching}\label{app:zeros}
%%%%%%%%%%%%%%%%%%%%%%%%%%%%%%%%%%%%%%%%%%%%%%%%%%%%%%%%%%%%%%%%%%%%%%%%%%%%%%%%%%%%%%%%%%
Our algorithms based on penalized Nash welfare require an initial partial allocation in which every agent has positive value for her bundle. Such an allocation exists if and only if we can assign to every agent a distinct good of positive value. The following lemma shows that we can make this assumption without loss of generality.

\begin{lemma}\label{lem:zero-reduction}
Any algorithm for instances that admit a positive matching can be extended to arbitrary instances with non-negative additive valuations through a polynomial-time reduction that preserves its $\rho$-EF1 and $\rho$-EF$k$X guarantees, for every $\rho\in(0,1]$ and every integer $k\ge1$.
\end{lemma}

\begin{proof}
Consider the bipartite graph with vertex sets $N$ and $M$, and an edge between agent $i$ and good $g$ if and only if $v_i(g)>0$. Let $\mu$ be a maximum matching in this graph. If $\mu$ matches every agent, then the instance admits a positive matching, and we can directly apply the algorithm. Otherwise, let $U\subseteq N$ be the set of unmatched agents.

Starting from the agents in $U$, we consider all alternating paths, which use arbitrary edges from agents to goods and edges of $\mu$ from goods to agents. Let $R\subseteq N$ and $G_R\subseteq M$ be the sets of agents and goods reached in this way, respectively. Since $\mu$ is a maximum matching, every good in $G_R$ must be matched; otherwise, there would exist an augmenting path from an unmatched agent to an unmatched good. Furthermore, by the way we traverse the edges, every good in $G_R$ is matched to an agent in $R\setminus U$, and every agent in $R\setminus U$ is reached through the good to which she is matched. Consequently, $\mu$ induces a bijection between $R\setminus U$ and $G_R$.

By the definition of $R$ and $G_R$, every agent in $R$ has zero value for every good in $M\setminus G_R$. Furthermore, since $U\subseteq R$, every agent in $N\setminus R$ is matched to a good in $M\setminus G_R$ (otherwise, she would also belong to $R$). Thus, the instance restricted to the agents $N\setminus R$ and the goods $M\setminus G_R$ admits a positive matching, namely, the restriction of $\mu$.

We construct a complete allocation $\mathcal A$ of the original instance as follows:
\begin{itemize}
    \item We assign to each agent in $R\setminus U$ the good to which she is matched by $\mu$, and give each agent in $U$ an empty bundle.
    \item If $N\setminus R\ne\varnothing$, we run the algorithm with input the instance restricted to the agents $N\setminus R$ and the goods $M\setminus G_R$. Otherwise, since every agent has zero value for every good in $M\setminus G_R$, we assign all these goods to an arbitrary agent in $U$.
\end{itemize}
It remains to show that the EF1 and EF$k$X guarantees of the algorithm are preserved. Consider two distinct agents $i,j\in N$. If $i,j\in N\setminus R$, then the corresponding guarantees follow directly from those of the allocation computed by the algorithm, since the bundles of these agents are exactly those computed by the algorithm on the restricted instance, and their values are unchanged. If $i\in R$ and $j\in N\setminus R$, then, since $A_j\subseteq M\setminus G_R$, $v_i(A_j)=0$. Finally, if $j\in R$ (and $i$ is arbitrary), then $A_j$ contains at most one good or consists entirely of goods for which every agent has zero value. Thus, whenever at least one of the two agents belongs to $R$, the EF1 and EF$k$X conditions hold exactly for every $k\ge1$. Therefore, the approximation guarantees of the algorithm in terms of EF1 and EF$k$X are preserved.
\end{proof}

%%%%%%%%%%%%%%%%%%%%%%%%%%%%%%%%%%%%%%%%%%%%%%%%%%%%%%%%%%%%%%%%%%%%%%%%%%%%%%%%%%%%%%%%%%
\section{Tightness of the Exact Penalized Nash Welfare Algorithm}\label{app:sharpness}
%%%%%%%%%%%%%%%%%%%%%%%%%%%%%%%%%%%%%%%%%%%%%%%%%%%%%%%%%%%%%%%%%%%%%%%%%%%%%%%%%%%%%%%%%%
We show that the EF$k$X guarantee of \Cref{thm:exact-parameter} is tight for every $k\geq 1$ and every choice of the penalty $\gamma$. To this end, we present two families of instances corresponding to the two bounds in the analysis: one for untouched bundles and one for touched bundles. Our examples establish that the guarantee cannot be improved without further restricting the permitted executions of the algorithm, even when starting from a singleton allocation of maximum Nash welfare.

\begin{proposition}\label{prop:sharpness}
For every $\gamma\in(1,\phi]$, $k\ge1$, and every factor $\alpha$ larger than the EF$k$X guarantee of \Cref{thm:exact-parameter} (for $k=1$, the EFX guarantee $\gamma-1$), there exists a two-agent instance and an execution of \Cref{alg:exact}, starting from a singleton allocation of maximum Nash welfare, that computes an allocation that is not $\alpha$-EF$k$X. Consequently, among all $\gamma\in(1,\phi]$, the EF$k$X guarantee of the algorithm is maximized by $\gamma=\gamma_k$.
\end{proposition}

\begin{proof}
Recall that the EF$k$X guarantee of \Cref{thm:exact-parameter} is determined by the bound for untouched bundles when $\gamma\le\gamma_k$, and by the bound for touched bundles when $\gamma\ge\gamma_k$. We present a family of instances for each of these cases.

\medskip
\noindent 
\textbf{Case $\gamma\le\gamma_k$\,.} 
Consider an instance with two agents $i$ and $j$, and $k+2$ goods $a,x,y_1,\ldots,y_k$. Let $d>0$ be sufficiently small so that $(k+1)\cdot(1-1/\gamma+d)<1$; such a $d$ exists since $\gamma\le\gamma_k<1+1/k$. The valuations of the agents for the goods are given in the following table:
\[
\begin{array}{c|ccc}
 & a & x & y_\ell\\
\hline
i & 1 & \frac{v_j(x)}{1-v_j(x)} & 0\\[4pt]
j & 0 & 1-k\cdot(1-1/\gamma+d) & 1-1/\gamma+d
\end{array}
\]
Observe that $v_j(M)=1$ and, by the choice of $d$, we have $v_j(x)>v_j(y_\ell)$ for every $\ell\in\{1,\ldots,k\}$.

The singleton allocation $(\{a\},\{x\})$ has Nash welfare $v_j(x)$. Any other singleton allocation of positive Nash welfare assigns some good $y_\ell$ to agent $j$ and either $a$ or $x$ to agent $i$. Neither assignment yields higher Nash welfare, since $v_i(a)\cdot v_j(y_\ell)=v_j(y_\ell)<v_j(x)$ and $v_i(x)\cdot v_j(y_\ell)=v_j(x)/k\le v_j(x)$. Hence, $(\{a\},\{x\})$ is a singleton allocation of maximum Nash welfare.

Starting from this allocation, consider an execution of the algorithm that successively adds all goods $y_1,\ldots,y_k$ to the bundle of agent $j$. Each such \ADD{} operation is strictly improving since
\[
(\gamma-1)\cdot v_j(X_j)
\le(\gamma-1)\cdot(1/\gamma-d)
<1-1/\gamma+d=v_j(y_\ell)\,.
\]
The resulting allocation is $\mathcal X=(\{a\},\{x,y_1,\ldots,y_k\})$ with $v_j(X_j)=1$. This is a local optimum of the penalized Nash welfare:
\begin{itemize}
    \item No \ADD{} operation is possible since the pool is empty.
    \item No \DROP{} operation is improving since agent $i$ has a singleton bundle and every good in $X_j$ has value greater than $1-1/\gamma$ to agent $j$.
    \item No \MOVE{} operation is improving since agent $i$ has a singleton bundle and zero value for every good $y_\ell$, while moving $x$ from $X_j$ to $X_i$ leaves the penalized Nash welfare unchanged, as $(1+v_i(x))\cdot(1-v_j(x))=1$.
\end{itemize}
Hence, $\mathcal X$ is the allocation returned by the algorithm. By removing goods $y_1,\ldots,y_k$ from $X_j$, we obtain that the EF$k$X approximation factor of $\mathcal X$ is at most
\[
\frac{v_i(X_i)}{v_i(x)}
=\frac{1-v_j(x)}{v_j(x)}
=\frac{k\cdot(1-1/\gamma+d)}
{1-k\cdot(1-1/\gamma+d)}\,.
\]
As $d$ tends to zero, this ratio tends to $k(\gamma-1)/(k-(k-1)\gamma)$ from above; hence, for every $\alpha>k(\gamma-1)/(k-(k-1)\gamma)$, a sufficiently small $d$ yields an allocation that is not $\alpha$-EF$k$X.

\medskip
\noindent 
\textbf{Case $\gamma\ge\gamma_k$\,.} 
Consider an instance with two agents $i$ and $j$, and the goods $a$, $y$, $z_1,\ldots,z_{k-1}$, $w_1,\ldots,w_t$, and $w^*$, where $t=\lceil1/(\gamma-1)\rceil$ (for $k=1$, there are no goods $z_\ell$). The valuations of the agents for the goods are given in the table:
\[
\begin{array}{c|ccccc}
 & a & y & z_\ell & w_\ell & w^*\\
\hline
i & 1 & 0 & 0 & 1/t & \gamma-1\\
j & 0 & 1 & 0 & 0 & 0
\end{array}
\]
Clearly, $(\{a\},\{y\})$ is a singleton allocation of maximum Nash welfare since $y$ is the only good of positive value to agent $j$ and $a$ is the most valuable good for agent $i$ (recall that $\gamma-1<1$ and $1/t\le\gamma-1$). We argue that it is also a local optimum of the penalized Nash welfare. Since both agents have singleton bundles, no \DROP{} or \MOVE{} operation is possible. Furthermore, both agents have value $1$ for their bundles, while $v_i(g)\le\gamma-1$ (for the goods $w_\ell$, this follows from the choice of $t$) and $v_j(g)=0$ for every good $g$ in the pool. 
Hence, adding $g$ to the bundle of agent $i$ would change the penalized Nash welfare by a factor of
\[
\frac{1+v_i(g)}{\gamma}\le\frac{1+\gamma-1}{\gamma}=1\,,
\]
while adding $g$ to the bundle of agent $j$ would change it by a factor of $1/\gamma<1$. Therefore, no \ADD{} operation is strictly improving either.

Consider now an execution of ECE in which agent $j$ receives goods $z_1,\ldots,z_{k-1}$, followed by goods $w_1,\ldots,w_t$, and finally good $w^*$. This execution is possible since, immediately before each of these goods is assigned, agent $i$ has value at most $1$ for the bundle of agent $j$, and thus $j$ is a source in the envy graph; moreover, the envy graph has no cycles, since agent $j$ has value $0$ for the bundle of agent $i$. Let $\mathcal A$ be the resulting complete allocation. By removing the $k$ goods $y,z_1,\ldots,z_{k-1}$ from $A_j$, we obtain that the EF$k$X approximation factor of $\mathcal A$ is at most
\[
\frac{v_i(A_i)}{v_i(A_j\setminus\{y,z_1,\ldots,z_{k-1}\})}
=\frac{1}{t\cdot(1/t)+\gamma-1}
=\frac{1}{\gamma}\,.
\]
Thus, the bound of $1/\gamma$ is tight.
\end{proof}

%%%%%%%%%%%%%%%%%%%%%%%%%%%%%%%%%%%%%%%%%%%%%%%%%%%%%%%%%%%%%%%%%%%%%%%%%%%%%%%%%%%%%%%%%%
\section{Maximin Share Guarantees of the Penalized Nash Welfare Algorithms}\label{app:shares}
%%%%%%%%%%%%%%%%%%%%%%%%%%%%%%%%%%%%%%%%%%%%%%%%%%%%%%%%%%%%%%%%%%%%%%%%%%%%%%%%%%%%%%%%%%
Besides the envy-based guarantees established in \Cref{sec:exact,sec:polynomial}, the two penalized Nash welfare algorithms for $k=2$ also achieve approximation guarantees in terms of pairwise and groupwise maximin shares. We first define these notions and show that the reduction to instances with a positive matching preserves the corresponding guarantees.

\begin{definition}[Maximin shares]\label{def:mms}
For an agent $i\in N$, a set of goods $T\subseteq M$, and an integer $\ell\ge1$, let
\[
\MMS_i(\ell,T)=\max_{(T_1,\ldots,T_\ell)}\min_{1\le r\le\ell}v_i(T_r)\,,
\]
where the maximum is taken over all partitions of $T$ into $\ell$ bundles, allowing empty bundles. For any $\rho\in(0,1]$, an allocation $\mathcal A$ is $\rho$-GMMS if, for every agent $i\in N$ and every coalition of agents $S\subseteq N$ with $i\in S$,
\[
v_i(A_i)\ge\rho\cdot\MMS_i\left(|S|,\bigcup_{j\in S}A_j\right).
\]
An allocation is $\rho$-PMMS if the condition holds for all coalitions of size two ($|S|=2$), and $\rho$-MMS if it holds for the coalition $S=N$.
\end{definition}

As in the analysis of the envy-based guarantees, we can restrict our attention to instances that admit a positive matching. We show that the reduction presented in \Cref{app:zeros} also preserves approximation guarantees in terms of MMS, PMMS, and GMMS.

\begin{lemma}\label{lem:zero-reduction-shares}
The reduction of \Cref{lem:zero-reduction} preserves the approximation guarantees of any algorithm in terms of MMS, PMMS, and GMMS.
\end{lemma}

\begin{proof}
We use the notation introduced in the proof of \Cref{lem:zero-reduction} and let $\mathcal A$ be the complete allocation obtained by applying the reduction. Recall that every agent in $R\setminus U$ is assigned a single good, every agent in $U$ is given an empty bundle (except possibly when $R=N$, in which case one of these agents is assigned goods for which all agents have value $0$), and every agent in $R$ has value $0$ for every good in $M\setminus G_R$. We start with GMMS. Let $S\subseteq N$ and $i\in S$. 
\begin{itemize}[leftmargin=20pt]
    \item $i\in N\setminus R$. Consider a partition of $\bigcup_{j\in S}A_j$ into $|S|$ bundles that attains the maximin share of agent $i$. Since $R\ne N$, every agent $j\in S\cap R$ has a singleton or an empty bundle. For every such agent $j$, we modify the partition so as to exclude the goods in $A_j$ and reduce the number of bundles by one:
\begin{itemize}
    \item If $A_j=\{g\}$, we remove the bundle of the partition that contains $g$ and distribute all its goods other than $g$ among the remaining bundles.
    \item If $A_j=\varnothing$, we merge any two bundles of the partition (note that there are always at least two bundles, as $i\notin R$).
\end{itemize}
Since the valuations are non-negative, each of these operations reduces the number of bundles by one without decreasing their minimum value to agent $i$. After performing these operations for every agent in $S\cap R$, we obtain a partition of $\bigcup_{j\in S\setminus R}A_j$ into $|S\setminus R|$ bundles. Consequently,
\[
\MMS_i\left(|S|,\bigcup_{j\in S}A_j\right)
\le
\MMS_i\left(|S\setminus R|,\bigcup_{j\in S\setminus R}A_j\right).
\]
Hence, the GMMS approximation guarantee for agent $i$ with respect to the coalition $S\setminus R$ in the reduced instance also holds with respect to the coalition $S$ in the original instance.

\item $i\in R$. Since agent $i$ has value $0$ for every good in $M\setminus G_R$, the only goods in $\bigcup_{j\in S}A_j$ for which she may have positive value are those assigned to agents in $S\cap(R\setminus U)$. If there are fewer than $|S|$ goods of positive value to agent $i$, then every partition into $|S|$ bundles contains at least one bundle that $i$ values as $0$, and thus $i$'s maximin share is $0$. Otherwise, since these goods belong to agents in $S\cap(R\setminus U)$, each of whom has a single good, we have $S\subseteq R\setminus U$, and every agent in $S$ has a singleton bundle containing a good of positive value to agent $i$. Hence, in every partition into $|S|$ bundles, either some bundle has value $0$ to agent $i$ or each bundle contains exactly one of these goods. In the latter case, one of the bundles contains the good in $A_i$, and thus has value $v_i(A_i)$. Consequently,
\[
\MMS_i\left(|S|,\bigcup_{j\in S}A_j\right)\le v_i(A_i)\,.
\]
Therefore, $\mathcal A$ is GMMS with respect to every agent in $R$.
\end{itemize}

The same arguments show that the reduction preserves MMS and PMMS guarantees, independently of whether the algorithm provides a GMMS guarantee. For MMS, by setting $S=N$, we obtain that the maximin share of every agent in $N\setminus R$ in the original instance is at most her maximin share in the reduced instance. For PMMS, consider two distinct agents $i,j\in N$. If $i,j\in N\setminus R$, then the guarantee follows directly from that of the algorithm. If $i\in N\setminus R$ and $j\in R$, then, by setting $S=\{i,j\}$ in the above argument, we obtain $\MMS_i(2,A_i\cup A_j)\le\MMS_i(1,A_i)=v_i(A_i)$. Finally, since $\mathcal A$ is GMMS with respect to every agent in $R$, it is also MMS and PMMS with respect to these agents.
\end{proof}

The main idea now is to bound the total value of every bundle containing at least two goods. For the PMMS guarantee, we additionally exploit the fact that whenever the total value of such a bundle is large, its value after removing a suitably chosen good is small. The structural properties established for the exact and threshold algorithms allow us to derive the PMMS and GMMS guarantees of both algorithms through a common analysis.

\begin{theorem}\label{thm:shares}
The allocation computed by \Cref{alg:exact} with penalty $\gamma=\gamma_2$ is simultaneously $(\phi-1)$-PMMS and $1/(3\gamma_2)$-GMMS. The allocation computed by \Cref{alg:polynomial} with $k=2$ is simultaneously $(1-\delta)(\phi-1)$-PMMS and $(1-\delta)/(3\gamma_2)$-GMMS. Combined with the reduction of \Cref{lem:zero-reduction}, the same guarantees can be achieved on every instance.
\end{theorem}

\begin{proof}
By \Cref{lem:zero-reduction-shares}, it suffices to consider instances that admit a positive matching. Let $\mathcal X$ be the partial allocation obtained at the end of the local search and $\mathcal A$ be the complete allocation obtained using ECE. Since the local search keeps the partial allocation positive and ECE does not decrease the value of any agent for her own bundle, we have $v_i(A_i)>0$ for every agent $i\in N$. For every agent $i\in N$, define the additive valuation $u_i$ such that, for every good $g\in M$,
\[
u_i(g)=
\begin{cases}
v_i(g)/v_i(A_i), & \text{for \Cref{alg:exact}};\\
(1-\delta)\cdot v_i(g)/v_i(A_i), & \text{for \Cref{alg:polynomial}}.
\end{cases}
\]
Clearly, $u_i(A_i)\le1$. Since maximin shares scale linearly with the valuations, to establish the desired GMMS and PMMS guarantees for both algorithms, it suffices to show that, with respect to $u_i$, the groupwise and pairwise maximin shares of every agent $i\in N$ are at most $3\gamma_2$ and $\phi$, respectively.

Consider any agent $i\in N$ and any coalition $S\subseteq N$ with $i\in S$. Using the same argument as in the proof of \Cref{lem:zero-reduction-shares}, we can remove from $S$ every agent other than $i$ whose bundle contains at most one good without decreasing the maximin share of agent $i$. In particular, for an agent with a singleton bundle, we remove the part of a maximin share partition that contains her good and distribute the remaining goods of that part among the other parts. For an agent with an empty bundle, we simply merge two parts. In either case, the minimum value of the remaining parts does not decrease.

\medskip
\noindent
{\bf GMMS.} We first show that $u_i(A_j)\le3\gamma_2$ for every pair of distinct agents $i,j\in N$ with $|A_j|\ge2$. Clearly, this holds whenever $u_i(A_j)\le2$. In particular, if $A_j$ is touched, then $u_i(A_j)\le\gamma_2<2$ by \Cref{lem:structure}(a) and \Cref{lem:last-insertion} for \Cref{alg:exact}, and by \Cref{lem:scaling}(c) for \Cref{alg:polynomial}. Similarly, if $A_j$ is untouched and $A_j=X_i$, then $u_i(A_j)\le u_i(A_i)\le1$. It therefore remains to consider the case where $u_i(A_j)>2$ and $A_j=X_\ell$ for some agent $\ell\ne i$. By \Cref{lem:structure}(b) and \Cref{lem:structure}(c) for \Cref{alg:exact} (and since $v_i(X_i)\le v_i(A_i)$), and by \Cref{lem:scaling}(a) and (b) for \Cref{alg:polynomial}, for every good $g\in X_\ell$, we have
\begin{equation}\label{eq:shares-contributions-1}
\frac{v_\ell(g)}{v_\ell(X_\ell)}
\ge\frac{\gamma_2-1}{\gamma_2}
\end{equation}
and
\begin{equation}\label{eq:shares-contributions-2}
u_i(g)\le\frac{v_\ell(g)}{v_\ell(X_\ell\setminus\{g\})}\,.
\end{equation}
If $v_\ell(g)\le v_\ell(X_\ell)/2$ for every good $g\in X_\ell$, then $v_\ell(X_\ell\setminus\{g\})\ge v_\ell(X_\ell)/2$ for every such good, and thus, by \eqref{eq:shares-contributions-2},
\[
u_i(X_\ell)
\le\sum_{g\in X_\ell}
\frac{v_\ell(g)}{v_\ell(X_\ell\setminus\{g\})}
\le\sum_{g\in X_\ell}
\frac{2\cdot v_\ell(g)}{v_\ell(X_\ell)}
=2\,.
\]
This contradicts our assumption that $u_i(A_j)>2$. Hence, there exists a good $g^*\in X_\ell$ such that $v_\ell(g^*)>v_\ell(X_\ell)/2$, and thus
$v_\ell(g^*)>v_\ell(X_\ell)-v_\ell(g^*)
=v_\ell(X_\ell\setminus\{g^*\})$.
By \eqref{eq:shares-contributions-2} for $g=g^*$, we have
\[
u_i(g^*)\le
\frac{v_\ell(g^*)}{v_\ell(X_\ell\setminus\{g^*\})}\,.
\]
Furthermore, for every good $g\in X_\ell\setminus\{g^*\}$, since the bundle $X_\ell\setminus\{g\}$ contains $g^*$, we have $v_\ell(X_\ell\setminus\{g\})\ge v_\ell(g^*)$. Hence, by \eqref{eq:shares-contributions-2},
\begin{align*}
u_i(X_\ell\setminus\{g^*\})
&=\sum_{g\in X_\ell\setminus\{g^*\}}u_i(g)
\le\sum_{g\in X_\ell\setminus\{g^*\}} \frac{v_\ell(g)}{v_\ell(X_\ell\setminus\{g\})}
\le\sum_{g\in X_\ell\setminus\{g^*\}} \frac{v_\ell(g)}{v_\ell(g^*)}
=\frac{v_\ell(X_\ell\setminus\{g^*\})}{v_\ell(g^*)}\,.
\end{align*}
Combining the upper bounds on $u_i(g^*)$ and $u_i(X_\ell\setminus\{g^*\})$, we obtain
\begin{align}
u_i(A_j)
=u_i(g^*)+u_i(X_\ell\setminus\{g^*\})
\le\frac{v_\ell(g^*)}{v_\ell(X_\ell\setminus\{g^*\})} +\frac{v_\ell(X_\ell\setminus\{g^*\})}{v_\ell(g^*)}\,. \label{eq:to-bound}
\end{align}
Since $|X_\ell|\ge2$, there exists a good $g\in X_\ell\setminus\{g^*\}$, and thus, by \eqref{eq:shares-contributions-1},
\[
v_\ell(X_\ell\setminus\{g^*\})
\ge v_\ell(g)
\ge\frac{\gamma_2-1}{\gamma_2}\cdot v_\ell(X_\ell)\,.
\]
Consequently,
\begin{align*}
1<
\frac{v_\ell(g^*)}{v_\ell(X_\ell\setminus\{g^*\})}
=\frac{v_\ell(X_\ell)}{v_\ell(X_\ell\setminus\{g^*\})}-1
\le\frac{\gamma_2}{\gamma_2-1}-1
=\frac{1}{\gamma_2-1}\,.
\end{align*}
Since the function $x+1/x$ is increasing for $x\ge1$ (its derivative is $1-1/x^2\ge0$), by \eqref{eq:to-bound}, we obtain
\[
u_i(A_j)
\le\frac{1}{\gamma_2-1}+\gamma_2-1
=3\gamma_2\,.
\]
The equality follows from the fact that $2\gamma_2^2-\gamma_2-2=0$, which implies that $1/(\gamma_2-1)=2\gamma_2+1$.

Consider now any agent $i\in N$ and any coalition $S\subseteq N$ with $i\in S$. By the argument at the beginning of the proof, we can assume that $|A_j|\ge2$ for every agent $j\in S\setminus\{i\}$. Since the minimum value of the bundles in any partition is at most their average value, the maximin share of agent $i$ with respect to $u_i$ is at most
\[
\frac{1}{|S|}\sum_{j\in S}u_i(A_j)
\le\frac{1+3\gamma_2\cdot(|S|-1)}{|S|}
\le3\gamma_2\,,
\]
where the inequalities follow from $u_i(A_i)\le1$ and the bound $u_i(A_j)\leq 3\gamma_2$ that we established above for every $j\in S\setminus\{i\}$.

\medskip
\noindent
{\bf PMMS.} Consider any two distinct agents $i,j\in N$. If $|A_j|\le1$, then, by the argument at the beginning of the proof, removing agent $j$ from the coalition $\{i,j\}$ cannot decrease the maximin share of agent $i$, and the pairwise maximin share of agent $i$ with respect to $u_i$ is at most $u_i(A_i)\le1$. Suppose instead that $|A_j|\ge2$.
If $u_i(A_j)\le2\phi-1$, then, for any partition $(B_1,B_2)$ of $A_i\cup A_j$, we have
\[
\min\{u_i(B_1),u_i(B_2)\}
\le\frac{u_i(A_i)+u_i(A_j)}{2}
\le\frac{1+2\phi-1}{2}
=\phi\,.
\]
It therefore remains to consider the case where $u_i(A_j)>2\phi-1$. Since $2\phi-1>2$, by the GMMS analysis, we have $A_j=X_\ell$ for some agent $\ell\ne i$ and there exists a good $g^*\in X_\ell$ such that $v_\ell(g^*)>v_\ell(X_\ell\setminus\{g^*\})$.

Observe that if
\[
\frac{v_\ell(g^*)}{v_\ell(X_\ell\setminus\{g^*\})}\le\phi\,,
\]
then, by \eqref{eq:to-bound} and the monotonicity of $x+1/x$ for $x\ge1$, we would have $u_i(A_j)\le\phi+1/\phi=2\phi-1$, contradicting our assumption that $u_i(A_j)>2\phi-1$. Hence, it must be the case that
\[
\frac{v_\ell(g^*)}{v_\ell(X_\ell\setminus\{g^*\})}>\phi\,.
\]
By the upper bound on $u_i(X_\ell\setminus\{g^*\})$ established in the GMMS analysis and since $A_j=X_\ell$, we have
\[
u_i(A_j\setminus\{g^*\})
\le\frac{v_\ell(X_\ell\setminus\{g^*\})}{v_\ell(g^*)}
<\frac{1}{\phi}\,.
\]
For any partition $(B_1,B_2)$ of $A_i\cup A_j$, exactly one of the two bundles contains $g^*$, while the other is a subset of $A_i\cup(A_j\setminus\{g^*\})$. Since $u_i$ is additive and non-negative with $u_i(A_i)\le1$, we obtain
\[
\min\{u_i(B_1),u_i(B_2)\}
\le u_i(A_i)+u_i(A_j\setminus\{g^*\})
<1+\frac{1}{\phi}
=\phi\,.
\]
Therefore, the pairwise maximin share of agent $i$ with respect to $u_i$ is at most $\phi$ in all cases.
\end{proof}

The restriction to $k=2$ in \Cref{thm:shares} is not essential. For every $k\ge1$, the same proof, with $\gamma_k$ in place of $\gamma_2$ and using that $1/(\gamma_k-1)=k\gamma_k+k-1$ (since $k\gamma_k^2-\gamma_k-k=0$), shows that the allocation computed by \Cref{alg:exact} with penalty $\gamma=\gamma_k$ is simultaneously $(\phi-1)$-PMMS and $1/((k+1)\gamma_k+k-2)$-GMMS, and the allocation computed by \Cref{alg:polynomial} is simultaneously $(1-\delta)(\phi-1)$-PMMS and $(1-\delta)/((k+1)\gamma_k+k-2)$-GMMS. Thus, the PMMS guarantee does not depend on $k$, while the GMMS guarantee tends to $0$ as $k$ grows.

%%%%%%%%%%%%%%%%%%%%%%%%%%%%%%%%%%%%%%%%%%%%%%%%%%%%%%%%%%%%%%%%%%%%%%%%%%%%%%%%%%%%%%%%%%
\section{Complexity of Globally Maximizing Penalized Nash Welfare}\label{app:hardness}
%%%%%%%%%%%%%%%%%%%%%%%%%%%%%%%%%%%%%%%%%%%%%%%%%%%%%%%%%%%%%%%%%%%%%%%%%%%%%%%%%%%%%%%%%%
The running-time analysis in \Cref{sec:integer,sec:polynomial} concerns the computation of local optima of the penalized Nash welfare. Here, we establish the computational hardness of finding a global optimum. In particular, we show that the problem is strongly NP-hard for every fixed penalty $\gamma\in(1,3/2)$, a range that contains $\gamma_k$ for every $k\ge2$.

\begin{theorem}\label{thm:hardness}
For every fixed $\gamma\in(1,3/2)$, computing a partial allocation of maximum penalized Nash welfare is strongly NP-hard, even for instances with $m=2n$ and polynomially bounded integer values.
\end{theorem}

\begin{proof}
We reduce from the problem Numerical 3-Dimensional Matching, which is strongly NP-complete \citep[problem SP16]{GareyJ79}. An instance of this problem consists of three lists of positive integers $x_1,\ldots,x_n$, $y_1,\ldots,y_n$, and $z_1,\ldots,z_n$, and a target integer $b$. The objective is to partition these integers into $n$ triples, each containing one integer from each of the three lists and having sum equal to $b$. Without loss of generality, we assume that the sum of all $3n$ integers is $nb$, since otherwise the instance admits no solution. In particular, every integer of the instance is at most $nb$.

We construct an instance with $n$ agents and $2n$ goods. There is an agent $i$ associated with each integer $z_i$, and two sets of goods $\{g^X_1,\ldots,g^X_n\}$ and $\{g^Y_1,\ldots,g^Y_n\}$ associated with the integers in the first and second lists, respectively. Let $\Delta=2nb+1$ and $L=8\Delta$. For every agent $i\in N$ and every $j\in\{1,\ldots,n\}$, let
\begin{align*}
v_i(g^X_j)&=L+2x_j+z_i;\\
v_i(g^Y_j)&=L+\Delta+2y_j+z_i\,.
\end{align*}
Observe that all values are positive integers and are polynomially bounded in $n$ and $b$. We will show that the instance of Numerical 3-Dimensional Matching admits a solution if and only if some (equivalently, every) partial allocation of maximum penalized Nash welfare assigns to every agent $i$ two goods $g^X_j$ and $g^Y_\ell$ with $x_j+y_\ell+z_i=b$. Since this property can be checked in polynomial time, any algorithm that computes a partial allocation of maximum penalized Nash welfare can be used to decide Numerical 3-Dimensional Matching.

Suppose first that the instance of Numerical 3-Dimensional Matching admits a solution. For every triple $(x_j,y_\ell,z_i)$ in the solution, we assign goods $g^X_j$ and $g^Y_\ell$ to agent $i$. Since $x_j+y_\ell+z_i=b$,
\[
v_i(X_i)=2L+\Delta+2(x_j+y_\ell+z_i)=2L+\Delta+2b\,.
\]
Furthermore, since every agent receives exactly two goods, we have
\[
\Phi_\gamma(\mathcal X)
=\prod_{i\in N}\frac{v_i(X_i)}{\gamma^{|X_i|-1}}
=\left(\frac{2L+\Delta+2b}{\gamma}\right)^n\,.
\]

Now let $\mathcal X$ be any partial allocation of maximum penalized Nash welfare; by the above,
\[
\Phi_\gamma(\mathcal X)\ge
\left(\frac{2L+\Delta+2b}{\gamma}\right)^n\,.
\]
We first argue that $|X_i|=2$ for every agent $i\in N$. By the definitions of $\Delta$ and $L$, for every agent $i\in N$ and every good $g\in M$, $L\le v_i(g)<L+2\Delta=5L/4$, since $2y_j+z_i\le2(y_j+z_i)\le2nb<\Delta$ for all $i,j$. Since $\Phi_\gamma(\mathcal X)>0$, every agent receives at least one good. Suppose that there exists an agent $i$ with $|X_i|=1$.
\begin{itemize}
\item If there is a good $g$ in the pool, then adding it to $X_i$ strictly increases the penalized Nash welfare. Indeed, since $|X_i|=1$, we have $v_i(X_i)<5L/4$. Combining this with $\gamma<3/2$ yields
\[
(\gamma-1)\cdot v_i(X_i)
<\frac{1}{2}\cdot\frac{5L}{4}
=\frac{5L}{8}
<L\le v_i(g)\,.
\]
Hence, by \eqref{eq:add}, the ratio of the penalized Nash welfare after and before adding $g$ to $X_i$ is
\[
\frac{v_i(X_i)+v_i(g)}{\gamma\cdot v_i(X_i)}
>\frac{v_i(X_i)+(\gamma-1)\cdot v_i(X_i)}
{\gamma\cdot v_i(X_i)}
=1\,.
\]

\item Otherwise, if the pool is empty, since all $2n$ goods are allocated and $|X_i|=1$, there must exist an agent $j$ with $|X_j|\ge3$. Consider moving any good $g\in X_j$ from $X_j$ to $X_i$. Since $|X_j\setminus\{g\}|\ge2$ and every agent has value between $L$ and $5L/4$ for every good, we have
\[
v_i(g)\cdot v_j(X_j\setminus\{g\})
\ge 2L^2
>\frac54 L \cdot \frac54 L
>v_i(X_i)\cdot v_j(g)\,.
\]
Hence, by \eqref{eq:move}, the ratio of the penalized Nash welfare after and before moving $g$ from $X_j$ to $X_i$ is
\[
\frac{(v_i(X_i)+v_i(g))\cdot(v_j(X_j)-v_j(g))}
{v_i(X_i)\cdot v_j(X_j)}
>1\,.
\]
\end{itemize}
In either case, there exists an operation that strictly increases the penalized Nash welfare, contradicting the optimality of $\mathcal X$. Therefore, every agent must receive at least two goods, and since there are exactly $2n$ goods, we have $|X_i|=2$ for every agent $i\in N$.
Consequently,
\begin{align*}
\sum_{i\in N}v_i(X_i)
&=2nL+n\Delta+2\sum_{i=1}^n(x_i+y_i+z_i)\\
&=n(2L+\Delta+2b)\,.
\end{align*}
Note that this sum does not depend on how the goods are distributed, as long as every agent receives two goods.
By the arithmetic--geometric mean inequality, we have
\[
\Phi_\gamma(\mathcal X)
=\frac{1}{\gamma^n}\cdot\prod_{i\in N}v_i(X_i)
\le
\left(\frac{2L+\Delta+2b}{\gamma}\right)^n\,.
\]
By the above lower bound on $\Phi_\gamma(\mathcal X)$, the inequality must hold with equality. Since equality in the arithmetic--geometric mean inequality holds if and only if all terms are equal, for every agent $i\in N$, we have
\[
v_i(X_i)=\frac{1}{n}\sum_{j\in N}v_j(X_j)=2L+\Delta+2b\,.
\]
We finally argue that every agent receives one good of each type. If an agent $i$ is assigned two goods $g^X_j$ and $g^X_{j'}$ of type $X$, then $v_i(X_i) \leq 2L+2nb<2L+\Delta$, since $x_j+x_{j'}+z_i\le nb$. Similarly, if an agent is assigned two goods of type $Y$, then $v_i(X_i) \geq 2L+2\Delta>2L+\Delta+2b$, since $\Delta=2nb+1>2b$. Both cases contradict the fact that $v_i(X_i) = 2L+\Delta+2b$.

Therefore, every agent $i$ receives two goods $g^X_j$ and $g^Y_\ell$ such that $v_i(X_i)=2L+\Delta+2(x_j+y_\ell+z_i)=2L+\Delta+2b$. Hence, $x_j+y_\ell+z_i=b$. Conversely, if some partial allocation of maximum penalized Nash welfare assigns to every agent $i$ two goods $g^X_j$ and $g^Y_\ell$ with $x_j+y_\ell+z_i=b$, then, since every good is allocated exactly once, these triples form a solution. Since the reduction can be implemented in polynomial time and all values are polynomially bounded in $n$ and $b$, computing a partial allocation of maximum penalized Nash welfare is strongly NP-hard.
\end{proof}

%%%%%%%%%%%%%%%%%%%%%%%%%%%%%%%%%%%%%%%%%%%%%%%%%%%%%%%%%%%%%%%%%%%%%%%%%%%%%%%%%%%%%%%%%%
\section{Additional Fairness Guarantees of Layered Drafting}\label{app:layered}
%%%%%%%%%%%%%%%%%%%%%%%%%%%%%%%%%%%%%%%%%%%%%%%%%%%%%%%%%%%%%%%%%%%%%%%%%%%%%%%%%%%%%%%%%%
In addition to the EF1 and EF$k$X guarantees for $k\geq 2$ established in \Cref{sec:layered}, the allocations computed by \Cref{alg:layered} satisfy approximate EFX and GMMS. These guarantees depend on the threshold $\theta$, and they are the reason for choosing $\theta$ as small as possible subject to maximizing the EF$k$X guarantee. As in the analysis of the GMMS guarantee of the penalized Nash welfare algorithms in \Cref{app:shares}, the main idea is to bound the total value of every bundle containing at least two goods.

\begin{proposition}\label{cor:layered-shares}
For every $k\ge2$ and every pair of thresholds $\theta\ge k$ and $\lambda\in(1,\theta)$, the allocation computed by \Cref{alg:layered} is simultaneously $1/\theta$-EFX and $1/\theta$-GMMS. In particular, for $\theta=\theta^*$ and $\lambda=\lambda^*$ as in \Cref{cor:layered}, it is EF1, $(k+\sqrt{k^2+4}-2)/(2k)$-EF$k$X, $1/\theta^*$-EFX and $1/\theta^*$-GMMS, where $1/\theta^*=\lambda^*-1$, which equals $\sqrt2-1\approx0.414$ for $k=2$.
\end{proposition}

\begin{proof}
If $m\leq n$, then every bundle of the allocation computed by \Cref{alg:layered} contains at most one good, and thus the allocation is both EFX and GMMS. We thus assume that $m > n$. Let $\mathcal X$ be the partial allocation obtained at the end of the drafting phase and $\mathcal A$ be the complete allocation obtained using ECE. We first show that $v_i(X_j)\le\theta\cdot v_i(X_i)$ for every pair of distinct agents $i,j\in N$ with $|X_j|\ge2$. Recall that $\theta\ge k\ge2$ and $1<\lambda<\theta$. Since $|X_j|\ge2$, $j\in C_2\cup C_3$. Using \Cref{lem:association} and the same pairings as in the proof of the EF1 guarantee in \Cref{lem:layered-partial}, we distinguish between the following three cases.

\begin{itemize}
    \item If $i\in C_1$, then $X_i=\{h_i\}$, $v_i(h_j)\le v_i(h_i)$, and each of the at most $k$ goods in $X_j\setminus\{h_j\}$ has value at most $v_i(h_i)/\theta$. Hence,
    \[
    v_i(X_j)
    \le v_i(h_i)+\frac{k}{\theta}\cdot v_i(h_i)
    \le2\cdot v_i(X_i)
    \le\theta\cdot v_i(X_i)\,.
    \]

    \item If $i\in C_2\cup C_3$ and $i$ precedes $j$ in the drafting order, then $v_i(h_j)\le\theta\cdot v_i(h_i)$ by rows~3, 5, and~7 of the second display of \Cref{lem:association}, since $\lambda<\theta$ and $\theta/\lambda<\theta$. Furthermore, agent $i$ participates in at least as many drafting rounds as agent $j$. By pairing each good chosen by $j$ during drafting with the good chosen by $i$ in the same round (as in the proof of \Cref{lem:layered-partial}), we have $v_i(X_j\setminus\{h_j\})\le v_i(X_i\setminus\{h_i\})$. Hence,
\[
v_i(X_j)
\le\theta\cdot v_i(h_i)+v_i(X_i\setminus\{h_i\})
\le\theta\cdot v_i(X_i)\,.
\]

    \item If $i\in C_2\cup C_3$ and $j$ precedes $i$ in the drafting order, then $v_i(h_j)\le v_i(h_i)$ by \Cref{lem:association}. Furthermore, the value agent $i$ has for the first good chosen by $j$ during drafting is at most $v_i(h_i)$, since this good belongs to $P_0$, by the first display of \Cref{lem:association}. By pairing each subsequent good chosen by $j$ with the good chosen by $i$ in the previous round, the total value of these subsequent goods is at most $v_i(X_i\setminus\{h_i\})$. Hence,
    \[
    v_i(X_j)
    \le2\cdot v_i(h_i)+v_i(X_i\setminus\{h_i\})
    \le2\cdot v_i(X_i)
    \le\theta\cdot v_i(X_i)\,.
    \]
\end{itemize}
Consider now any agent $i\in N$ and any bundle $A_j$ with $|A_j|\ge2$. If $A_j$ is untouched, then $A_j=X_\ell$ for some agent $\ell\in N$. By the above analysis (or trivially if $\ell=i$) and since $v_i(X_i)\le v_i(A_i)$, we have
\[
v_i(A_j)=v_i(X_\ell)
\le\theta\cdot v_i(X_i)
\le\theta\cdot v_i(A_i)\,.
\]
If $A_j$ is touched, then, by \Cref{lem:layered-partial}, $v_i(g)\le v_i(X_i)$ for every agent $i\in N$ and good $g$ that remains unallocated after drafting, since $\min\{\theta,\lambda+k-1,k+1\}\ge1$. Hence, by \Cref{lem:last-insertion} with $\beta=1$, we have
\[
v_i(A_j)\le2\cdot v_i(A_i)\le\theta\cdot v_i(A_i)\,.
\]
Consequently, $v_i(A_j)\le\theta\cdot v_i(A_i)$ for every pair of agents $i,j\in N$ with $|A_j|\ge2$.

\medskip
\noindent
{\bf EFX.} Since removing the good from a singleton bundle leaves an empty bundle, and since $v_i(A_j)\le\theta\cdot v_i(A_i)$ for every pair of agents $i,j\in N$ with $|A_j|\ge2$, the allocation $\mathcal A$ is $1/\theta$-EFX.

\medskip
\noindent
{\bf GMMS.} Consider any agent $i\in N$ and any coalition $S\subseteq N$ with $i\in S$. As in the proof of \Cref{lem:zero-reduction-shares}, we can remove from $S$ every agent other than $i$ whose bundle contains at most one good without decreasing the maximin share of agent $i$. Hence, we can assume that $|A_j|\ge2$ for every agent $j\in S\setminus\{i\}$. Since the minimum value of the bundles in any partition is at most their average value, we have
\[
\MMS_i\left(|S|,\bigcup_{j\in S}A_j\right)
\le\frac{1}{|S|}\sum_{j\in S}v_i(A_j)
\le\frac{1+\theta\cdot(|S|-1)}{|S|}\cdot v_i(A_i)
\le\theta\cdot v_i(A_i)\,.
\]
Hence, $\mathcal A$ is $1/\theta$-GMMS.
\end{proof}

%%%%%%%%%%%%%%%%%%%%%%%%%%%%%%%%%%%%%%%%%%%%%%%%%%%%%%%%%%%%%%%%%%%%%%%%%%%%%%%%%%%%%%%%%%
\section{An Upper Bound on the EF1 Guarantee of ApproximateEF\texorpdfstring{$k$}{k}X}\label{app:frkw}
%%%%%%%%%%%%%%%%%%%%%%%%%%%%%%%%%%%%%%%%%%%%%%%%%%%%%%%%%%%%%%%%%%%%%%%%%%%%%%%%%%%%%%%%%%
We show that, for every $k\ge2$, the EF1 guarantee of the ApproximateEF$k$X algorithm of \citet[Algorithm~3]{FilosRatsikasKW26} is at most $(k+1)/(k(k+2))$; that is, for every $\varepsilon>0$, there exist an instance and an execution of the algorithm whose output is not $((k+1)/(k(k+2))+\varepsilon)$-EF1. The algorithm consists of three phases: it first computes a partial allocation using the G3PA algorithm, then allocates the goods of the pool that are \emph{critical}, i.e., particularly valuable to some agents compared to their bundles, and finally completes the allocation using ECE. In our example, G3PA returns a complete allocation, and thus the remaining two phases do not affect the outcome. We therefore describe only the steps of G3PA that are relevant to our analysis.

Starting from a singleton allocation, G3PA maintains a partial allocation $\mathcal X$ in which each bundle consists of either $1$ or $k+1$ goods (except possibly upon termination). In each iteration, as long as the pool is non-empty, the algorithm executes the first applicable step in the following sequence, where all values are with respect to the valuation of the agent who owns the bundle in question. The first four steps involve exchanges of goods between the bundles of the agents and the pool:
\begin{itemize}
    \item \textbf{Step 1.} Replace a singleton bundle with a good from the pool of strictly higher value.
    \item \textbf{Step 2.} Replace a bundle of $k+1$ goods with a good from the pool whose value is strictly larger than $(k+2)/(k+1)$ times the bundle value.
    \item \textbf{Step 3.} Replace a singleton bundle with a set of $k+1$ goods from the pool whose value is strictly larger than $(k+1)/(k+2)$ times the bundle value.
    \item \textbf{Step 4.} Replace a good in a bundle of $k+1$ goods with a good from the pool of strictly higher value.
\end{itemize}
The goods that are removed from an agent's bundle are returned to the pool. If none of these steps applies, the algorithm considers a modified envy graph defined with respect to the valuation functions
\[
\widetilde v_i(X_j)=
\begin{cases}
v_i(X_j), & \text{if } |X_j|=1;\\
\frac{k+2}{k+1}\cdot v_i(X_j), & \text{if } |X_j|=k+1.
\end{cases}
\]
The modified envy graph contains an edge from agent $i$ to agent $j$ whenever $\widetilde v_i(X_j)\ge\widetilde v_i(X_i)$; no ties arise in our example, so it does not matter whether this inequality is weak or strict. In \textbf{Step~5}, the algorithm eliminates directed cycles in the modified envy graph by exchanging bundles along these cycles. If the graph is acyclic and contains a source with a singleton bundle, then, in \textbf{Step~6}, the algorithm assigns to the corresponding agent her $k$ favorite goods from the pool (or all remaining goods if the pool contains fewer than $k$ goods). The remaining steps are not relevant to our example.

Now consider an instance with three agents $i,j,q$ and goods $a,b,c,x_1,\ldots,x_{k+1},y_1,\ldots,y_{k+1}$. Let $d\in(0,1)$. The valuations of the agents for the goods are given in the table:
\[
\begin{array}{c|ccccc}
 & a & b & c & x_\ell & y_\ell\\
\hline
v_i & 1 & 0 & 0 & 1 & \frac{1}{k+2}+\frac{d}{k+1}\\[4pt]
v_j & 0 & 1 & 0 & 1 & 0\\
v_q & 2 & 0 & 1 & 0 & 0
\end{array}
\]
Since ApproximateEF$k$X may start from any singleton allocation, we consider an execution of G3PA starting from $(\{a\},\{b\},\{c\})$.
Initially, Step~1 is not applicable, since $v_i(g)\le1=v_i(a)$, $v_j(g)\le1=v_j(b)$, and $v_q(g)=0$ for every good $g$ in the pool, and Step~2 is not applicable, since no bundle contains $k+1$ goods. Step~3 is applicable to agent $j$ with the goods $x_1,\ldots,x_{k+1}$, since $v_j(\{x_1,\ldots,x_{k+1}\})=k+1>\frac{k+1}{k+2}\cdot v_j(b)$. Since G3PA may apply Step~3 to any agent and any set of $k+1$ goods that satisfy its condition, our execution replaces the bundle of agent $j$ with $\{x_1,\ldots,x_{k+1}\}$. After this replacement, Step~1 is still not applicable, since agent $i$ has value less than $1$ for every good in the pool and agent $q$ has value $0$ for every good in the pool, and Step~2 is not applicable to agent $j$, since $v_j(g)\le1<k+2=\frac{k+2}{k+1}\cdot v_j(X_j)$ for every good $g$ in the pool. The execution then applies Step~3 to agent $i$ with the goods $y_1,\ldots,y_{k+1}$, which is possible since $v_i(\{y_1,\ldots,y_{k+1}\})=\frac{k+1}{k+2}+d>\frac{k+1}{k+2}\cdot v_i(a)$. Now good $a$ is in the pool and $v_q(a)=2>1=v_q(c)$, so the algorithm applies Step~1 to replace the singleton bundle of agent $q$ with $\{a\}$, returning good $c$ to the pool.
At this point, $X_i=\{y_1,\ldots,y_{k+1}\}$, $X_j=\{x_1,\ldots,x_{k+1}\}$, $X_q=\{a\}$, and the pool consists of goods $b$ and $c$. None of Steps~1--4 applies. Step~1 is not applicable to agent $q$, the only agent with a singleton bundle, since $v_q(b)=0$ and $v_q(c)=1<2=v_q(a)$, and Step~3 is not applicable, since the pool contains only two goods. Steps~2 and~4 are not applicable to agent $i$, since she has value $0$ for every good in the pool, nor to agent $j$, since $v_j(b)=v_j(x_\ell)=1$ for every $\ell\in\{1,\ldots,k+1\}$ and $v_j(c)=0$.

The modified envy graph contains only the edge from agent $i$ to agent $j$.
Indeed, agent $q$ has value $0$ for every good in $X_i\cup X_j$, and agent $j$ has value $0$ for every good in $X_i\cup X_q$, so neither of them has an outgoing edge. Agent $i$ has an edge to agent $j$, since $\widetilde v_i(X_j)=\frac{k+2}{k+1}\cdot(k+1)=k+2>\widetilde v_i(X_i)$, but not to agent $q$, since
\[
\widetilde v_i(X_i)=\frac{k+2}{k+1}\cdot\left(\frac{k+1}{k+2}+d\right)=1+\frac{(k+2)d}{k+1}>1=\widetilde v_i(X_q)\,.
\]
Thus, the graph is acyclic, and Step~5 does not apply. Agent $q$ is a source with a singleton bundle (agent $i$ is also a source, but her bundle contains $k+1$ goods). Since the pool contains only two goods and $k\ge2$, in Step~6 the algorithm assigns both of them to agent $q$, after which the pool is empty and G3PA terminates. Let $\mathcal A$ be the resulting complete allocation. For every good $g\in A_j$, we have
\[
\frac{v_i(A_i)}{v_i(A_j\setminus\{g\})}
=\frac{\frac{k+1}{k+2}+d}{k}
=\frac{k+1}{k(k+2)}+\frac{d}{k}\,.
\]
As $d$ tends to zero, this ratio tends to $(k+1)/(k(k+2))$. Since $d$ can be arbitrarily small, the EF1 guarantee of ApproximateEF$k$X is at most $(k+1)/(k(k+2))$, which is, e.g., $3/8$ for $k=2$.
\end{document}